\documentclass[12pt]{article}
\usepackage{amsmath}
\usepackage{graphicx}
\usepackage{enumerate}
\usepackage{natbib}
\usepackage{url} %

\usepackage{amssymb,amsthm,booktabs}
\usepackage[hidelinks]{hyperref}
\newtheorem{theorem}{Theorem}
\newtheorem{proposition}{Proposition}
\newtheorem{corollary}{Corollary}
\theoremstyle{remark}
\newtheorem{remark}{Remark}
\newcommand{\figalt}[1]{}
\bibpunct{(}{)}{;}{a}{}{,}
\providecommand{\harvardurl}[1]{\url{#1}}

\newcommand{\blind}{0}

\hypersetup{pdftitle={Latent Covariate-Dependent Graphical Models}}
\if0\blind\hypersetup{pdfauthor={Yang Ni}}\fi

\begin{document}

\def\spacingset#1{\renewcommand{\baselinestretch}%
{#1}\small\normalsize} \spacingset{1}

\if0\blind
{
  \title{\bf Latent Covariate-Dependent Graphical Models}
  \author{Yang Ni\\
    Department of Statistics and Data Science\\
    The University of Texas at Austin\\
    \texttt{yang.ni@austin.utexas.edu}}
  \date{}
  \maketitle
} \fi

\if1\blind
{
  \bigskip
  \bigskip
  \bigskip
  \begin{center}
    {\LARGE\bf Latent Covariate-Dependent Graphical Models}
\end{center}
  \medskip
} \fi

\bigskip
\begin{abstract}
Graphical models describe conditional independence among observed variables, but the variables of interest, e.g., personality traits and cellular processes, are often latent and measured with error. Factor models typically take such variables to be independent, whereas their dependence is often of primary interest and may differ across units. Allowing dependence creates an identifiability problem, since different representations can give the same measurement distribution. We propose a latent covariate-dependent graphical model in which each entry of the latent precision matrix varies with covariates. Under rank and coverage conditions, the measurements determine which covariates affect each latent variable, and equivalent representations can mix two latent variables only when the covariates affecting one are among those affecting the other. We give a necessary and sufficient criterion for an entry to be zero in every representation, nonzero in every representation, or ambiguous. Hence the data can identify which covariates change an edge even when they cannot determine whether it is present. A penalized likelihood estimator consistently recovers this classification and the graph among latent variables whose loading directions are identified. Simulations and gene expression data illustrate the method.
\end{abstract}

\noindent%
\vfill

\newpage
\spacingset{1}

\section{Introduction}
Many scientific questions concern how variables relate to one another. Graphical models address such questions by representing the variables as nodes of a graph, with an edge between two nodes unless the corresponding variables are conditionally independent given the rest \citep{lauritzen1996}. For jointly Gaussian variables, the graph can be read from the inverse covariance matrix, or \emph{precision matrix}. Two variables are conditionally independent exactly when the corresponding off-diagonal entry is zero; thus, learning the graph amounts to finding the nonzero entries of this matrix \citep{meinshausen2006,yuanlin2007,friedman2008}.

These methods take the variables of interest to be observed. Often they are not. A psychologist who asks how personality traits relate to one another sees only responses to survey items. A biologist who asks how cellular processes such as proliferation and hormone signaling relate to one another in a tumor sees only the expression levels of individual genes. In both cases, each measurement is a noisy reflection of the latent variables, and may reflect several of them at once. Factor models express this by writing each measurement as a linear combination of a small number of latent factors plus error. The coefficients of one factor across the measurements form a column of the \emph{loading matrix}. The graph of scientific interest then has the factors as its nodes, and it cannot be obtained by applying a graphical model to the measurements. Since each measurement combines several factors and carries its own error, the precision matrix of the measurements does not in general inherit the zeros of the precision matrix of the factors. Methods that allow for latent variables in order to recover a graph among the observed ones \citep{chandrasekaran2012} address a different problem. There the latent variables are a nuisance, whereas here they are the nodes of the graph.

The dependence among the latent variables may also differ from one unit to another. The association between two cellular processes may differ across tumor types or vary with the cellular composition of a sample, and that between two traits may vary with age. For observed variables, covariate-dependent graphical models describe such heterogeneity by letting the graph, or the precision matrix that defines it, vary with covariates recorded for each unit \citep{liu2010,cheng2014,ni2019,ni2022,zhangli}. When each precision entry is a linear function of the covariates, a nonzero slope means that the corresponding conditional association changes with that covariate. Such a model separates two questions that are easily conflated, namely whether an edge is present at a given covariate value and whether it changes with a covariate. 
 Comparing the precision matrices of two groups, as in differential network analysis \citep{zhao2014}, is the special case of a single binary covariate.

We study both features together in a \emph{latent covariate-dependent graphical model}, in which any measurement may load on any factor and each entry of the precision matrix of the factors is a linear function of the covariates.

\begin{figure}[t]
\centering
\includegraphics[width=\linewidth]{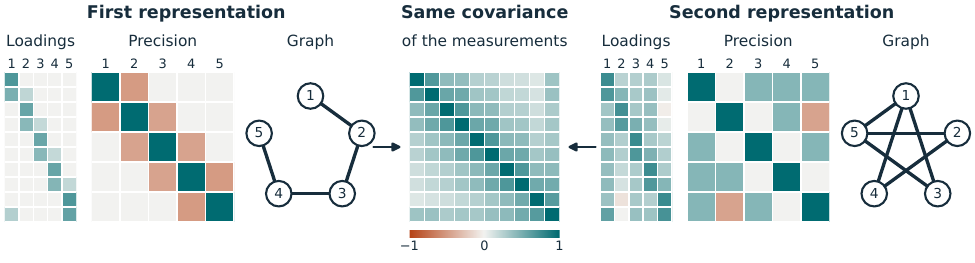}
\spacingset{1}
\caption{Two representations of the same measurement distribution at a fixed covariate value (constructed example). The factors in one are an invertible linear transformation of those in the other. Each pair of factors is joined by an edge in exactly one of the two graphs.}
\label{fig:indeterminacy}
\figalt{In the first representation, each measurement loads on one or two factors and the graph is the chain 1--2--3--4--5. In the second, most measurements load on several factors and the graph joins the six pairs that are not joined in the chain. Both give the same covariance matrix of the measurements.}
\end{figure}

The main challenge is that the measurements do not generally determine the factors. Replacing the factors by an invertible linear transformation of them, and adjusting the loading matrix to compensate, leaves the distribution of the measurements unchanged. The transformation alters the precision matrix of the factors, however, and can turn a zero entry into a nonzero one. Even exact knowledge of the conditional distribution of the measurements given the covariates may therefore leave the latent graph undetermined, as Figure~\ref{fig:indeterminacy} illustrates.

There are two established ways to remove this indeterminacy. Exploratory factor analysis selects a representation by convention, either taking the factors to be uncorrelated or rotating the loading matrix toward a simple pattern \citep{kaiser1958,hendrickson1964}. Such a convention has no particular connection to the dependence among the factors, and taking the factors to be uncorrelated excludes that dependence from the outset. Confirmatory approaches instead specify in advance which measurements load on which factors \citep{joreskog1969}, and the latent network models of \citet{epskamp} estimate a graph among the factors under such a specification. This requires prior knowledge that is often unavailable, for instance when a gene may take part in several cellular processes. Neither approach tells us what can be learned about the latent graph when such restrictions are not imposed.

A third possibility is to exploit differences across conditions. Changes in variance help identify simultaneous equations \citep{rigobon2003} and factor models. \citet{sentanafiorentini} exploit changes in factor variances, and \citet{stegeman} study groups with different factor strengths and a common factor correlation matrix. In these models the dependence among the factors, our object of interest, is absent or held fixed. In causal representation learning, interventions help distinguish latent causal variables \citep{squires2023,varicimultinode}, and the ambiguity that remains has been characterized through relations in a latent directed graph \citep{jinsyrgkanis}. Those results concern directed graphs. Here, the graph is undirected and non-causal, the covariates can be observational, and identification uses only conditional second moments of the measurements.

Our starting point is that the way in which the latent graph changes with the covariates can itself distinguish the factors, a blessing of heterogeneity. Each covariate has a matrix of slopes, one for each entry of the precision matrix. We say that a covariate \emph{affects} a factor if the corresponding row of its slope matrix is nonzero, and we call the set of covariates affecting a factor its \emph{membership}. Different covariates generally affect different but overlapping sets of factors, and the overlaps leave a trace in the measurements. Under a rank condition, the rank of a slope matrix counts the factors that its covariate affects, and the rank of two such matrices placed side by side counts the factors affected by either covariate. These ranks can be recovered from the conditional covariance of the measurements even when the loading matrix is unknown.

Our identifiability theory shows that under the rank and other intuitive conditions the data determine the memberships up to relabeling of the factors, and that the memberships in turn describe exactly what the data leave undetermined. A multiple of one loading column can be added to another precisely when the first factor's membership is contained in that of the second. These inclusion relations characterize all changes of coordinates allowed by the model. In particular, if no membership contains another, the entire graph is identified at every covariate value. There is an algebraic connection to \citet{draisma}, who determine the transformations preserving a concentration model for a specified graph. Here the sets of affected factors must first be recovered from noisy measurements.

When memberships are nested or repeated, the graph is only partly identified, and equivalent representations of the same data can disagree about whether a given edge is present. Yet the identified part can be exactly the feature of interest. All representations may agree that one covariate changes the edge between two factors and that another does not, even though a change of factor coordinates can make that edge present or absent at any fixed covariate value. The data then reveal which covariates change the edge although they cannot reveal whether the edge is present. For example, the data may show that one treatment alters the association between proliferation and immune activity in a tumor and that another does not, even though they cannot determine whether the two are associated without treatment. We give a necessary and sufficient criterion for an individual precision entry or slope to be zero in every representation, nonzero in every representation, or ambiguous.

The rank argument also guides estimation, which proceeds in two steps. The first step estimates the memberships from sample versions of these ranks, one covariate at a time. It is consistent and can be applied when only group covariance matrices are available, but an error made at an early stage cannot be corrected later. The second step therefore estimates the loadings, memberships and precision coefficients jointly by penalized likelihood, with a penalty that favors representations in which each covariate affects as few factors as possible. The first step also safeguards the second. We keep the likelihood fit only if its penalized objective is no larger than that of the first-step estimate, and this comparison lets us establish consistency of the estimator as computed, without assuming that a nonconvex optimization reaches its global minimum. From the resulting fit, we classify individual entries, and we report a graph on the pairs of factors whose loading columns are identified up to scale. We illustrate both summaries with gene expression in tumors.

\section{Identification of Latent Graphs and Their Changes}\label{sec:id}
\subsection{Model}
Let $X\in\mathbb R^d$ denote the observed covariates and $Y\in\mathbb R^p$ the measurements centered at their conditional means given $X$. We model each measurement as a linear combination of $q<p$ latent factors $Z$ plus measurement error. Writing $\Omega(x)=\operatorname{cov}(Z\mid X=x)^{-1}$, we assume
\begin{equation}
 Y=\Lambda Z+\epsilon,\qquad
 C(x)=\operatorname{cov}(Y\mid X=x)=\Lambda\Omega(x)^{-1}\Lambda^\top+\Psi,
 \qquad \Omega(x)=H_0+\sum_{h=1}^d x_hH_h .\label{eq:model}
\end{equation}
We call~\eqref{eq:model} a latent covariate-dependent graphical model. The entry $\Lambda_{ij}$ is the loading of measurement $i$ on factor $j$.
The matrix $\Lambda$ is assumed to have full column rank.

The errors $\epsilon$ are uncorrelated with each other and with $Z$ conditionally on $X$.  
We call the covariate value $x=0$ the \emph{reference profile}. The symmetric matrix $H_0=\Omega(0)$ is the latent precision at this profile. We refer to $H_0$ as the \emph{intercept} and to its nonzero off-diagonal entries as \emph{intercept edges}. The symmetric matrices $H_h$ ($h\ge1$) are the \emph{slopes} for the individual covariates.
 We assume that the latent precision $\Omega(x)$ is uniformly bounded and positive definite, with eigenvalues bounded away from zero, on the covariate support. This assumption restricts the coefficients and the covariate range jointly. \citet{zhangli} use the same linear form for the precision matrix of observed variables and give sufficient conditions for its positive definiteness. Since $\Omega(x)$ is affine in $x$, positive definiteness extends to the convex hull of the support, but it cannot hold for all $x\in\mathbb R^d$ unless every slope is zero. We also assume finite second moments for $X$, nonsingular $\operatorname{cov}(X)$, and a fixed covariate coding with zero in the convex hull of its support.

The graph at $x$ has an edge $j-k$ when $\Omega_{jk}(x)\ne0$. Under conditional Gaussianity of $Z$, it is the conditional independence graph. Its standardized weights are the partial correlations
\[
 \rho_{jk}(x)=-\Omega_{jk}(x)/\{\Omega_{jj}(x)\Omega_{kk}(x)\}^{1/2}.
\]
For $h\ge1$ and $j<k$, a \emph{changing edge} $(h,j,k)$ means that $H_{h,jk}\ne0$. This definition concerns the unstandardized precision entry. For instance, a change in $\Omega_{jj}(x)$ alone can alter a partial correlation even if the off-diagonal entry stays constant.

\subsection{Identifiability Conditions and Equivalent Representations}
Without further conditions, model~\eqref{eq:model} is not identifiable. For any invertible matrix $B$, replacing $Z$ by $B^{-1}Z$, $\Lambda$ by $\Lambda B$, and each $H_b$ by $B^\top H_bB$ leaves the distribution of the measurements unchanged. We impose two conditions on the way in which the covariates affect the factors. Let  $H_h[:,j]$ denote the $j$th column of $H_h$. The \emph{active set} $S_h=\{j:H_h[:,j]\ne0\}$  lists the factors affected by covariate $h$. Conversely, the membership $I_j=\{h:j\in S_h\}$ lists the covariates that affect factor $j$. 
We assume \emph{full coverage} of the factors and \emph{full rank} on each active set,
\[
 \bigcup_{h=1}^d S_h=\{1,\ldots,q\},\qquad
 \operatorname{rank}(H_h)=|S_h|\quad(h=1,\ldots,d).
\]
Thus every factor responds to some covariate, and each nonempty block $H_h[S_h,S_h]$ is nonsingular. 

For example, a slope with a single changing off-diagonal entry has two affected factors and rank two, which satisfies the rank condition. The condition fails when only the two entries on the path 1--2--3 change, since it then has three affected factors but rank two. Section S1 illustrates both conditions.

Note that the two conditions constrain only the ranks and the joint coverage of the slopes; the factors that each covariate affects need not be known a priori and are determined from the data. The conditions place no restriction on the intercept edges or on the loading matrix. 

We establish identifiability in three steps. 

\underline{Step 1: from measurements to reduced slopes.}
Although the conditional covariance $C(x)$ of the measurements can be directly identified from the observations, the latent precision $\Omega(x)$ is hidden behind the unknown loading matrix and the measurement noise. To uncover it, we find the space spanned by the loading columns, remove the noise, and invert what remains.

The noise covariance $\Psi$ does not vary with the covariates, so it drops out of any covariance between a covariate and the products of the measurements. Let $M_h=E[(X_h-EX_h)YY^\top]$, for $h=1,\ldots,d$. Each $M_h$ has the form $\Lambda N_h\Lambda^\top$ for a $q\times q$ matrix $N_h$, so its columns lie in $\operatorname{col}(\Lambda)$. Under the coverage and rank conditions, every factor is affected by some covariate, and the columns of $[M_1,\ldots,M_d]$ span all of $\operatorname{col}(\Lambda)$ (Section S1). The rank of this concatenation therefore gives $q$. Let $Q$ contain an orthonormal basis of this space, $P=QQ^\top$, and $C=E[YY^\top]$.

Next, we separate the measurement noise from the factor signal. The signal lies in the loading space, so projecting onto the orthogonal complement of that space leaves only noise, $(I-P)C=(I-P)\Psi$. Since $\Psi$ is diagonal, we obtain
\[
 \psi_i=\frac{e_i^\top(I-P)Ce_i}{e_i^\top(I-P)e_i}.
\]
The denominator is positive provided that no coordinate vector $e_i$ lies in the loading space. We assume this throughout. It is equivalent to the \emph{deletion condition} that deleting any one row of $\Lambda$ leaves its rank unchanged.

Finally, we express the signal in the basis $Q$. Since the loading columns lie in the span of $Q$, we have $\Lambda=QA$ with $A=Q^\top\Lambda$ invertible, and hence $Q^\top[C(x)-\Psi]Q=A\Omega(x)^{-1}A^\top$. Inverting this $q\times q$ matrix gives the \emph{reduced precision}
\begin{equation}
 K(x)=\{Q^\top[C(x)-\Psi]Q\}^{-1}
     =K_0+\sum_{h=1}^d x_hK_h,\qquad K_b=A^{-\top}H_bA^{-1}.
 \label{eq:reduced}
\end{equation}
The nonsingularity of $\operatorname{cov}(X)$ makes the $K_b$ unique for a given basis $Q$. The \emph{reduced slopes} $K_h$ are thus the slopes $H_h$ expressed in coordinates that depend on the unknown matrix $A$. We cannot yet recover $A$, but the same $A$ appears in every $K_b$.

\underline{Step 2: from ranks to memberships.}
We now count the factors affected by a given set of covariates. The rank condition gives $\operatorname{col}(H_h)=\operatorname{span}\{e_j:j\in S_h\}$, and $A$ is invertible, so
\[
 \operatorname{col}(K_h)=A^{-\top}\operatorname{span}\{e_j:j\in S_h\}.
\]
For $T\subseteq\{1,\ldots,d\}$, let $[K_h]_{h\in T}$ denote the horizontal concatenation of the reduced slopes indexed by $T$. Its column space is the sum of the individual column spaces, and hence
\begin{equation}
 r(T)=\operatorname{rank}\,[K_h]_{h\in T}=\Bigl|\bigcup_{h\in T}S_h\Bigr|,\qquad r(\varnothing)=0.
 \label{eq:ranks}
\end{equation}
Thus $r(T)$ is the number of factors affected by at least one covariate in $T$.

Next, we convert these counts into memberships. Let $V\subseteq\{1,\ldots,d\}$, and let $c(V)=\#\{j:I_j\subseteq V\}$ be the number of factors whose memberships are contained in $V$. Since $I_j\subseteq V$ exactly when factor $j$ is unaffected by every covariate outside $V$,
\[
 c(V)=q-r(\{1,\ldots,d\}\setminus V).
\]
Let $n(V)=\#\{j:I_j=V\}$ denote the \emph{multiplicity} of $V$. Since $c(V)=\sum_{W\subseteq V}n(W)$, the multiplicities follow recursively in order of increasing $|V|$,
\[
 n(V)=c(V)-\sum_{W\subsetneq V}n(W),
\]
starting from $n(\varnothing)=c(\varnothing)=0$, which holds by coverage. For example, if $d=2$, $r(\{1\})=r(\{2\})=2$, and $r(\{1,2\})=3$, then $c(\{1\})=c(\{2\})=1$ and $c(\{1,2\})=3$, so that $n(\{1\})=n(\{2\})=n(\{1,2\})=1$. The ranks determine the multiplicity of each membership but attach no labels to the factors.

\underline{Step 3: equivalent representations.}
Finally, we determine which changes of factor coordinates remain possible. Two representations are \emph{equivalent} if they satisfy the model conditions and give the same observational distribution of $(Y,X)$. By Step~1, equivalent representations have the same loading space, the same noise covariance and, in a common basis $Q$, the same reduced coefficients $K_b$. Writing $\widetilde\Lambda$ and $\widetilde H_b$ for the loadings and precision coefficients of a second representation, there is therefore an invertible matrix $B$ with
\[
 \widetilde\Lambda=\Lambda B,\qquad \widetilde H_b=B^\top H_bB,\qquad\text{for~~} b=0,\dots, d,
\]
where the second identity follows from~\eqref{eq:reduced}.

The memberships restrict $B$ through the kernels of the slopes. By Step~2, the two representations have the same memberships with the same multiplicities, so we can relabel the factors of the second representation to give it the active sets $S_h$. Under the rank condition, the kernel of a slope is spanned by the coordinate vectors of the unaffected factors. Hence, for $h=1,\ldots,d$,
\[
 \ker H_h=\ker\widetilde H_h=N_h,\qquad N_h=\operatorname{span}\{e_j:j\notin S_h\}.
\]
Since $\ker\widetilde H_h=B^{-1}\ker H_h$, we need $BN_h=N_h$ for every $h$. Thus $Be_j\in N_h$ whenever $j\notin S_h$, which forces $B_{ij}=0$ if some covariate affects factor $i$ but not factor $j$. Equivalently,
\begin{equation}
 B_{ij}=0\quad\text{whenever}\quad I_i\nsubseteq I_j .
 \label{eq:group}
\end{equation}
Conversely, an invertible $B$ with this zero pattern maps each $N_h$ onto itself. The transformed slopes then have the original kernels, and hence the original active sets and nonsingular active blocks, and taking $\widetilde Z=B^{-1}Z$ leaves $Y$ unchanged. The equivalent representations are therefore exactly those of this form.

The zero pattern is most easily read through the loading columns,
\[
 \widetilde\Lambda e_j=\sum_{i:\,I_i\subseteq I_j}B_{ij}\,\Lambda e_i .
\]
A new column $j$ can combine the original column $j$ only with columns whose memberships are contained in $I_j$, since mixing in any other factor would make the new factor $j$ respond to a covariate outside $I_j$. The span of a loading column is its \emph{loading line}, which specifies the relative contributions of a factor to the measurements up to a common scale and sign. The loading line of factor $j$ is the same in every equivalent representation exactly when the sum has the single term $i=j$, that is, when $c(I_j)=1$, so that every other factor is affected by some covariate that does not affect factor $j$. When comparing precision coefficients, we fix the scale of each factor by setting the corresponding diagonal entry of $H_0$ to one. Theorem~\ref{th:graph} summarizes Steps~1 to~3.

\begin{theorem}[Memberships and equivalent coordinates]\label{th:graph}
Suppose that model~\eqref{eq:model} satisfies the coverage, rank, and deletion conditions. Then the following hold.
\begin{enumerate}
\item[(i)] The multiplicities $n(V)$ of the memberships are identified.
\item[(ii)] After relabeling the factors to match memberships, the equivalent representations are exactly those with $\widetilde\Lambda=\Lambda B$ and $\widetilde H_b=B^\top H_bB$ $(b=0,\dots, d)$ for an invertible $B$ satisfying~\eqref{eq:group}.
\item[(iii)] The loading line of factor $j$ is identified if and only if $c(I_j)=1$. On any pair of identified lines, the precision coefficients normalized to unit intercept diagonal are identified up to a common choice of signs.
\item[(iv)] All loading lines are identified up to permutation if and only if no membership contains another. In that case the graph and the magnitudes of the partial correlations are identified at every supported profile.
\end{enumerate}
\end{theorem}
All proofs are given in Section S1.
The theorem distinguishes three situations. If the memberships are pairwise incomparable, $B$ is diagonal, and every loading line and the whole graph are identified. If $I_i=I_j$ for some $i\ne j$, columns $i$ and $j$ can be mixed in both directions. If $I_i\subsetneq I_j$, column $i$ can be added to column $j$ but not conversely. Section~\ref{sec:edge} examines what can still be learned in the last two situations.

When a loading line is not identified, the data can still confine it to a subspace. Since $\ker K_h=AN_h$, for each membership $V$ we have
\begin{equation}
 Q\bigcap_{h\notin V}\ker K_h
   =\operatorname{span}\{\Lambda e_i:I_i\subseteq V\},
 \label{eq:subspace}
\end{equation}
where an empty intersection means the whole reduced space. This subspace has dimension $c(V)$ and contains the loading line of every factor with membership $V$.

Identification of the whole graph requires pairwise incomparable memberships, and by the antichain bound of \citet{sperner} at most $\binom{d}{\lfloor d/2\rfloor}$ factors can have them (Section S1).

\begin{remark}[Conditions on a subset of covariates]\label{rem:subset}
The coverage and rank conditions can be imposed on only a subset of \emph{designated} covariates, chosen in advance. If the memberships are defined by this subset, the results below continue to hold with the slopes of the other covariates unrestricted (Section S1).
\end{remark}

\subsection{Identification of Individual Edges and Slopes}\label{sec:edge}
When some loading lines are not identified, a given precision entry may be zero in one equivalent representation and nonzero in another. We now ask when all representations nevertheless agree on whether an entry is zero, beginning with an example.

Consider three factors and two covariates with
\begin{equation}\label{eq:example}
 \Omega(x)=
 \begin{pmatrix}
 1&0&a x_1\\
 0&1&a x_2\\
 a x_1&a x_2&1
 \end{pmatrix},\qquad |x_1|,|x_2|\le1,\quad 0<a<1/\sqrt{2}.
\end{equation}
The active sets are $S_1=\{1,3\}$ and $S_2=\{2,3\}$, both active blocks are nonsingular, and the memberships are $I_1=\{1\}$, $I_2=\{2\}$, and $I_3=\{1,2\}$. Since $I_1$ and $I_2$ are strict subsets of $I_3$, the matrices allowed by~\eqref{eq:group} are
\[
 B=\begin{pmatrix} b_{11}&0&b_{13}\\ 0&b_{22}&b_{23}\\ 0&0&b_{33}\end{pmatrix},
 \qquad b_{11}b_{22}b_{33}\ne0.
\]
The first two loading lines are identified, whereas any linear combination of the first two columns can be added to the third. For the pair of factors 1 and 3,
\[
 \{B^\top\Omega(x)B\}_{13}=b_{11}\,(b_{13}+a\,b_{33}\,x_1).
\]
Three conclusions follow. First, the intercept $b_{11}b_{13}$ is arbitrary, so at any fixed profile the edge can be made present or absent. Second, the coefficient of $x_1$ is $a\,b_{11}b_{33}\ne0$ and the coefficient of $x_2$ is zero in every representation. All representations therefore agree that this entry changes with the first covariate and not with the second. Third, the size of the change is not identified. After normalization to unit intercept diagonal, the slope has absolute value $a|b_{33}|/(b_{13}^2+b_{23}^2+b_{33}^2)^{1/2}$, which can take any value in $(0,a]$.

The same reasoning applies to any pair $j\ne k$ and to any fixed linear combination $F=\sum_{b}w_bH_b$ of the coefficients, such as a single slope $H_h$, the intercept $H_0$, or the precision $\Omega(x)$ at a specified profile. Let $D_j=\{i:I_i\subseteq I_j\}$ index the columns that can enter column $j$. By~\eqref{eq:group},
\[
 (B^\top FB)_{jk}=\sum_{i\in D_j}\sum_{l\in D_k}B_{ij}F_{il}B_{lk},
\]
so the transformed entry depends on $F$ only through the rectangular submatrix $F[D_j,D_k]$. This submatrix can include diagonal entries of $F$ even though $j\ne k$. When a membership is repeated, any assignment of its indices to the corresponding factors can be used. Proposition~\ref{prop:entry} shows that the zero pattern of this submatrix settles the question.

\begin{proposition}[Zero status of an entry]\label{prop:entry}
Under the conditions of Theorem~\ref{th:graph}, let $j\ne k$ and let $F[D_j,D_k]$ be evaluated in any one representation. Across equivalent representations, the $(j,k)$ entry of $F$ is
\begin{enumerate}
\item always zero if and only if $F[D_j,D_k]=0$;
\item always nonzero if and only if $n(I_j)=n(I_k)=1$ and $F_{jk}$ is the only nonzero entry of $F[D_j,D_k]$;
\item zero in some representations and nonzero in others in every other case.
\end{enumerate}
\end{proposition}

In~\eqref{eq:example}, $D_1=\{1\}$ and $D_3=\{1,2,3\}$, so the submatrix for the pair of factors 1 and 3 is the first row of $F$. For $H_1$, $H_2$, and $H_0$ these rows are $(0,0,a)$, $(0,0,0)$, and $(1,0,0)$, respectively, and both memberships occur once. The slope for $x_1$ therefore falls under the second case, the slope for $x_2$ under the first, and the intercept entry under the third, in agreement with our direct calculation above.

The criterion does not require the original loading matrix. It can be applied to any one representation with matched memberships, and in particular to one constructed from the reduced coefficients $K_b$ as in Section~\ref{sec:est}.

The criterion concerns one entry at a time, and different ambiguous entries cannot in general all be made to vanish in the same representation. Moreover, agreement on zero status does not extend to magnitudes, as the example shows. Section~\ref{sec:free} therefore reports two summaries of the same fit. One is a graph on pairs of identified loading lines, for which normalized magnitudes have a common interpretation. The other classifies the zero status of individual entries, including those outside that graph.

\section{Sequential Estimation From Ranks}\label{sec:est}
We estimate the model in two steps. This section describes the first, which turns the identification argument of Section~\ref{sec:id} into an estimator. Section~\ref{sec:free} describes the second, a joint penalized likelihood fit.

One modification of the identification argument is needed. Step~2 of Section~\ref{sec:id} obtains the multiplicities from $c(V)$ for every set $V$ of covariates, which requires $2^d$ rank evaluations. Instead, we consider one covariate at a time and split each group of factors according to whether that covariate affects them, which requires at most $dq$ rank evaluations. The construction uses the fact that $r(T)$ counts the factors in the union of the active sets indexed by $T$. We adapt the reconstruction of such coverage functions by \citet{chakrabartyhuang}.

\subsection{Estimating the Reduced Coefficients}
We follow Step~1 of Section~\ref{sec:id} with sample moments of the observations $(Y_i,X_i)$, $i=1,\ldots,n$. For the loading space, let $\widehat M_h=n^{-1}\sum_i(X_{ih}-\bar X_h)Y_iY_i^\top$ for $h=1,\ldots,d$, and let $\widehat Q$ contain the leading $q$ left singular vectors of $[\widehat M_1,\ldots,\widehat M_d]$. For the noise, substituting $\widehat P=\widehat Q\widehat Q^\top$ and $\widehat C=n^{-1}\sum_iY_iY_i^\top$ in the projection formula of Section~\ref{sec:id} gives $\widehat\Psi$. In finite samples the formula can return a variance that is very small or not positive. We therefore replace any $\widehat\psi_i$ below $.01\,\widehat C_{ii}$ by that value.

For the reduced coefficients, \eqref{eq:reduced} involves the covariance at each profile, which cannot be estimated separately at every observed value of a continuous covariate. We use moments instead. Let $W=Q^\top(YY^\top-\Psi)Q$ and $\phi=(1,X^\top)^\top$, with components $\phi_0,\ldots,\phi_d$. Since $E(W\mid X)K(X)=I$ and $K(X)=\sum_b\phi_bK_b$, multiplying by $\phi_a$ and taking expectations gives the linear system
\[
 \sum_{b=0}^d E(\phi_a\phi_b W)K_b=E(\phi_a)I,\qquad a=0,\ldots,d.
\]
This system has a unique solution (Section S1). We solve the sample version of the system, with $\widehat Q$ and $\widehat\Psi$ in place of $Q$ and $\Psi$, and symmetrize the solutions to obtain $\widehat K_0,\ldots,\widehat K_d$. With group covariance estimates, we can instead invert the reduced signal covariance in each group and take differences from the reference group.

In fixed dimensions these estimates are root-$n$ consistent after orthogonal alignment, under the moment conditions stated in Section S1.

\subsection{Reconstructing Memberships and Loading Directions}
We take $q$ as given or estimate it by thresholding the singular values of $[\widehat M_1,\ldots,\widehat M_d]$. Ranks are also estimated by thresholding singular values, which requires the slopes to be on a common scale. We therefore whiten the reduced coordinates so that the estimated intercept becomes the identity. For positive definite $\widehat K_0$, let
\[
 \widehat T=\widehat K_0^{-1/2},\qquad L_h=\widehat T\widehat K_h\widehat T\qquad(h=1,\ldots,d).
\]
Whitening is a common change of coordinates and leaves the ranks unchanged.

The idea of the sequential recovery can be seen in~\eqref{eq:example}. The first slope has rank two, so it splits the three factors into two affected factors and one unaffected factor. The second slope also has rank two, and the joint rank is three. The second covariate must therefore affect the previously unaffected factor and exactly one of the other two. This gives the three memberships without first assigning labels to the factors.

In general, we process the covariates in a fixed order and obtain the sizes of the two parts of each group from~\eqref{eq:ranks}. We estimate the ranks by stacking the whitened slopes $L_h$ of the relevant covariates and counting the singular values above a threshold $\tau_n$. After the last covariate, the stack for an occurring membership $V$ contains the slopes of all covariates outside $V$. By~\eqref{eq:subspace}, its null space estimates, in whitened coordinates, the span of the loading columns with memberships contained in $V$. When this space has dimension one, let $\gamma_V$ be the unit right singular vector for the smallest singular value of the stack. Then $d_V=\widehat T\gamma_V$ gives the direction in reduced coordinates, and $\widehat Qd_V$ estimates the loading line. Section S2 gives the recursion and the treatment of inconsistent counts.

On the recovered lines, let the matrix $D$ collect the $d_V$ as columns. We estimate the coefficients by $\widehat G_b=D^\top\widehat K_bD$ for $b=0,\dots, d$, where $\widehat G_0$ has unit diagonal as our scale convention requires. For the slopes, rows and columns outside the inferred active sets are set to zero. A coefficient is selected when $|\widehat G_{b,jk}|>\lambda_n$, and an edge at a specified profile $x$ is selected when $|\widehat G_{0,jk}+\sum_h x_h\widehat G_{h,jk}|>\lambda_n$.

\begin{theorem}[Graph selection]\label{th:selection}
Suppose that the conditions of Theorem~\ref{th:graph} hold at a fixed model with fixed dimensions, that $q$ is known or consistently estimated, and that $\max_b\|\widehat K_b-O_n^\top K_bO_n\|_{\rm op}=O_p(a_n)$ for orthogonal matrices $O_n$ and some $a_n\to0$. If $\tau_n\to0$, $\lambda_n\to0$, and $a_n=o(\min\{\tau_n,\lambda_n\})$, then with probability tending to one the sequential procedure
\begin{enumerate}
\item[(i)] recovers all memberships, and
\item[(ii)] selects the correct off-diagonal support of every coefficient $H_b$, and of $\Omega(x)$ at any fixed finite collection of profiles, on pairs of identified lines.
\end{enumerate}
If the memberships are pairwise incomparable, (ii) holds for all pairs, up to a common permutation of the factors.
\end{theorem}

For root-$n$ estimates of the reduced coefficients, $a_n=n^{-1/2}$ and both thresholds can be positive multiples of $n^{-1/4}$. The restriction to a finite set of profiles matters. If an entry crosses zero, arbitrarily small errors in a slope can shift the crossing and change the selected graph near it. Theorem~\ref{th:selection} gives no uniform guarantee over such profiles.

\section{Learning Memberships and Changing Edges Jointly}\label{sec:free}
The sequential procedure assigns memberships one covariate at a time. An error in an early rank estimate can assign the wrong number of factors to a covariate, and later stages can split the resulting groups but cannot move a factor from one group to another. The second step of estimation removes this restriction. With individual observations, we estimate all slope matrices jointly by penalized likelihood, leaving the optimizer free to change every membership. The sequential fit serves as a benchmark that the joint fit must match or improve.

\subsection{Penalizing Active Rows}
The likelihood depends on the parameters only through the covariance function $C_\theta(x)$, which is the same for the coefficients $(\Lambda,H_b)$ and for $(\Lambda B,B^\top H_bB)$ with any invertible $B$. A criterion is therefore needed to select, among all changes of coordinates, those allowed by Theorem~\ref{th:graph}. The rank condition supplies one. We first remove the arbitrary factor scales by setting $\mathrm{diag}(H_0)=\mathbf 1$. For any invertible $B$ and any $h\ge1$, the matrix $B^\top H_hB$ has rank $r_h=\mathrm{rank}(K_h)$ and therefore at least $r_h$ nonzero rows,
\[
 \#\{j:B^\top H_hBe_j\ne0\}\ge r_h ,
\]
with equality for the true representation. A representation attaining equality in the sum over $h$ attains it for every $h$, so every active block is nonsingular, and coverage follows because the dimension of the common kernel is unchanged. Minimizing the total number of active rows of the slopes over all changes of coordinates thus gives precisely the representations in Theorem~\ref{th:graph}, subject to our scale convention.

We replace this count by a smooth penalty, which we add to the likelihood. With $\theta=(\Lambda,\Psi,H_0,\ldots,H_d)$ denoting the parameters, let
\[
 \ell_n(\theta)=\frac12\sum_{i=1}^n\bigl\{\log\det C_\theta(X_i)+Y_i^\top C_\theta(X_i)^{-1}Y_i\bigr\}
\]
denote the Gaussian negative log likelihood, up to a constant, with the factors integrated out and $C_\theta(x)$ as in~\eqref{eq:model}. Let $\Phi$ have rows $(1,X_i^\top)$ and let $s_h^2$ be the diagonal entry of $(\Phi^\top\Phi)^{-1}$ corresponding to covariate $h$, which reflects the variation in that covariate after adjustment for the other covariates. We minimize
\begin{equation}\label{eq:free}
 F_n(\theta)=\ell_n(\theta)+
 \alpha\sum_{h=1}^d\sum_{j=1}^q
 \log\left(1+\frac{\|H_he_j\|^2}{2s_h^2}\right)+B_n(\theta),\qquad \alpha>0.
\end{equation}
The row penalty acts like a count. Since $s_h^2$ is of order $1/n$, a fixed nonzero row costs $\alpha\log n+O_p(1)$, whereas a row of order $n^{-1/2}$ costs $O_p(1)$. The row penalty selects memberships, but it neither makes the entries within an active row sparse nor keeps the fitted factors from becoming nearly collinear. The term $B_n$ serves these two purposes,
\[
 B_n(\theta)=-\delta\log\det H_0+\frac{1}{\log n}\Bigl\{\gamma\sum_{j<k}\log(1+nH_{0,jk}^2)
 +\beta\sum_{h=1}^d\sum_{j\le k}\log\bigl(1+H_{h,jk}^2/s_h^2\bigr)\Bigr\},
\]
with weights $\beta,\gamma,\delta\ge0$. Since $H_0$ has unit diagonal, Hadamard's inequality gives $-\log\det H_0\ge0$, with equality only at the identity, and this term diverges as $H_0$ approaches singularity, which discourages nearly collinear loading directions. The two sums apply the function used in the row penalty to individual intercept and slope entries. Division by $\log n$ bounds the cost of a fixed nonzero entry, so that on compact regular sets $B_n$ is nonnegative and uniformly $O_p(1)$ and grows more slowly than the penalty for an additional active row. The asymptotic results below use only these two properties of $B_n$ and therefore hold for any fixed $\alpha>0$ and $\beta,\gamma,\delta\ge0$.
For all simulations and data analyses, we use $\alpha=.5$, $\beta=7$, $\gamma=1$, and $\delta=14$. Section S9 examines the sensitivity of the tumor analyses to these values.

\subsection{From One Joint Fit to Edge Decisions}
\underline{Units and initialization.}
The penalties and thresholds treat all slopes alike. We therefore fit the model with each $X_h$ divided by $a_h=(\sqrt n\,s_h)^{-1}$, the residual root mean square from regressing $X_h$ on an intercept and the other covariates. This leaves $\Omega(x)$ unchanged, makes the decisions invariant to the units of the covariates, and puts indicators and continuous covariates on comparable scales. We express the estimates below in the original units.

The first step then serves two purposes. The estimates of Section~\ref{sec:est} supply starting values for the optimizer, and the sequential procedure supplies a benchmark $\widetilde\theta$, which we call the \emph{comparison fit}. Since the likelihood requires all $q$ columns, the comparison fit completes the estimated directions to a basis and transforms every reduced coefficient accordingly, without thresholding. In finite samples, subtracting $\widehat\Psi$ can make the coefficient matrix of the sample linear system in Section~\ref{sec:est}, or the resulting $\widehat K_0$, fail to be positive definite. In such cases, we solve the system without this subtraction and use the solution only to initialize the optimizer. Section S2 gives the details.

\underline{Joint fit.}
We optimize~\eqref{eq:free} over the loadings, noise variances, and precision coefficients with every slope entry free, and write $\check\theta$ for the result. The objective is differentiable, and we use a gradient-based algorithm, limited-memory BFGS (Section S2). The estimator is
\[
 \widehat\theta=\arg\min\bigl\{F_n(\theta):\theta\in\{\check\theta,\widetilde\theta\}\bigr\},
\]
so that $F_n(\widehat\theta)\le F_n(\widetilde\theta)$ whenever the comparison fit is feasible. If only one of the two fits is feasible, we use it. If neither is, we withhold decisions.

\underline{Memberships and edges.}
Finally, we threshold the fitted coefficients. A covariate can act through several small entries in the same row. We therefore estimate memberships by comparing the Euclidean norm of the row, including the diagonal, with a cutoff, and mark individual entries that exceed the same cutoff. With $t_n=n^{-1/4}$, our choices are
\begin{align*}
 \widehat I_j&=\{h:\|\widehat H_h e_j\|_2>\lambda_{h,n}\},
 &\widehat D_j&=\{i:\widehat I_i\subseteq\widehat I_j\},\\
 M_{b,jk}&=\mathbf 1\{|\widehat H_{b,jk}|>\lambda_{b,n}\},
 &\lambda_{0,n}&=t_n,\qquad \lambda_{h,n}=t_n/(2a_h)\quad(h\ge1).
\end{align*}
We call an entry \emph{marked} if $M_{b,jk}=1$. On a slope, a mark puts both endpoints in the active set, but a row can be active without any marks.  The sets $\widehat D_j$ are the fitted counterparts of the sets $D_j$ in Section~\ref{sec:edge}. A pair is \emph{eligible} for the graph if $|\widehat D_j|=|\widehat D_k|=1$, so that both loading lines are identified under the fitted memberships. On eligible pairs we report the marked entries as selected edges or changes. An omitted pair is unresolved. If any membership is empty, we withhold all decisions.

\subsection{Accuracy Under Partial Identification}
When a membership repeats or contains another, the data cannot distinguish between equivalent representations, and the fit may be close to any of them. We therefore measure error after aligning the truth with the estimate by a matrix from the set $\mathcal G$ of matrices $B$ allowed by~\eqref{eq:group}.

We consider a fixed model satisfying the conditions of Theorem~\ref{th:graph}, with fixed dimensions, known $q$, and unit intercept diagonal, and assume the following.
\begin{enumerate}
\item[(C1)] The observations are independent and identically distributed with known conditional means, bounded covariates, finite fourth moments of the measurements, and positive measurement variances.
\item[(C2)] The initial basis for the loading space, noise covariance, and reduced coefficients have root-$n$ error after alignment.
\item[(C3)] Each of the rank, row, slope, and intercept thresholds tends to zero and diverges after multiplication by $\sqrt n$.
\item[(C4)] $F_n(\widehat\theta)\le F_n(\widetilde\theta)+O_p(1)$ when the comparison fit is available.
\item[(C5)] With probability tending to one, the estimates lie in a compact set with full column rank loadings and uniformly positive noise and precision matrices on the covariate support.
\end{enumerate}

\begin{theorem}[Joint estimation and selection]\label{th:free}
Under conditions (C1)--(C5), the fitted memberships are correct up to relabeling with probability tending to one. After this relabeling there are random $G_n\in\mathcal G$ with $\mathrm{diag}(G_n^\top H_0G_n)=\mathbf 1$ and $\|G_n\|_F+\|G_n^{-1}\|_F=O_p(1)$ such that
\begin{equation}\label{eq:orbit}
 \|\widehat\Lambda-\Lambda G_n\|_F+
 \|\widehat\Psi-\Psi\|_F+
 \max_{0\le b\le d}\|\widehat H_b-G_n^\top H_b G_n\|_F
 =O_p(n^{-1/2}).
\end{equation}
On pairs of identified lines, the normalized coefficients have root-$n$ error after sign alignment, and the selection of changing and intercept edges is jointly consistent.
\end{theorem}

Three of the conditions deserve comment. Condition (C4) holds by construction, since the estimator is the better of the optimized and comparison fits. The root-$n$ condition (C2) on the initial estimates holds for the moment construction of Section~\ref{sec:est} under the moment conditions of Section S1, provided the lower bound on the noise variances is not attained in the limit.  For the compactness condition (C5), Section S1 gives a sufficient conditioning check. 

\underline{Classification beyond the reported graph.}
The graph is restricted to eligible pairs. For an ineligible pair, all equivalent representations may still agree on whether a slope vanishes. Proposition~\ref{prop:entry} decides this from the rectangular submatrix $F[D_j,D_k]$, and we apply it to the fitted coefficients. For a fixed contrast $F=\sum_{b=0}^d w_bH_b$, let $\widehat F=\sum_b w_b\widehat H_b$ denote its estimate \emph{before} restricting the graph to identified directions. We collect the marked positions in the estimated rectangle,
\[
 \mathcal M_{jk}(F)=
 \{(i,l)\in\widehat D_j\times\widehat D_k:|\widehat F_{il}|>\delta_n\}.
\]
For $F=H_b$, the choice $\delta_n=\lambda_{b,n}$ reuses the marks above. With $\widehat m_j=\#\{i:\widehat I_i=\widehat I_j\}$ the estimated multiplicity of $I_j$, we classify the entry as
\[
 \widehat s_{jk}(F)=
 \begin{cases}
 \text{zero}&\text{if }\mathcal M_{jk}(F)=\varnothing,\\
 \text{nonzero}&\text{if }\mathcal M_{jk}(F)=\{(j,k)\},\quad
                       \widehat m_j=\widehat m_k=1,\\
 \text{ambiguous}&\text{otherwise.}
 \end{cases}
\]

\begin{corollary}[Classification of individual entries]\label{cor:status}
Under conditions (C1)--(C5), suppose that $\delta_n\to0$ and $\sqrt n\,\delta_n\to\infty$. After matching memberships, with probability tending to one $\widehat s_{jk}(F)$ equals the case of Proposition~\ref{prop:entry} that holds for the $(j,k)$ entry of $F$, simultaneously for all $j<k$ and any fixed finite collection of contrasts.
\end{corollary}

The classification is consistent because alignment by $G_n$ does not move zeros into or out of the rectangles (Section S1).

\section{Simulation Studies}\label{sec:simulation}
We evaluated the entrywise classification when some loading directions were unidentified and compared methods for selecting the graph when all directions were identified. Each setting used 100 independent data sets. 

\subsection{Classification Under Partial Identification}
The first study asks how reliably the three cases of Proposition~\ref{prop:entry} are recovered when memberships are nested and when they are repeated. With $A_{jk}=e_je_k^\top+e_ke_j^\top$, the two designs are
\[
\begin{array}{lll}
\text{\emph{Nested}}&q=3&H_1=.7A_{13},\quad H_2=.7A_{23};\\
\text{\emph{Repeated}}&q=5&H_1=.7(A_{13}+A_{45}),\quad H_2=.7A_{23},\quad H_3=.7A_{45}.
\end{array}
\]
Nested is~\eqref{eq:example} with $a=.7$, in which the third membership contains the other two. In Repeated, factors 4 and 5 share the membership $\{1,3\}$. Their mutual edge changes with covariates 1 and 3 in the generating representation, but a rotation of the two factors can diagonalize their common two-by-two slope block and remove both changes. In both designs $H_0=I_q$, the factors are conditionally Gaussian, there are $3q$ measurements with dense loadings, and the covariates are independent with $X_h=.6\tanh(\zeta_h)$ for standard normal $\zeta_h$.

Scoring should not depend on an arbitrary choice among equivalent representations. For every off-diagonal entry of each coefficient matrix we therefore compared the fitted classification with the population classification from Proposition~\ref{prop:entry}. We matched factors by membership. If either endpoint's membership had the wrong multiplicity, we counted the decision as withheld and therefore incorrect.

\begin{table}[htbp]\centering\small
\caption{Classification accuracy by population class for slopes and intercept entries. Withheld decisions count as errors. The last column gives the proportion withheld among all slopes. A dash indicates an empty class. Section S3 gives the counts.}\label{tab:classes}
\begin{tabular}{@{}lr rrr rr r@{}}\toprule
&&\multicolumn{3}{c}{Slope}&\multicolumn{2}{c}{Intercept}&\\
\cmidrule(lr){3-5}\cmidrule(lr){6-7}
Design & $n$ & Zero & Nonzero & Ambiguous & Zero & Ambiguous & Withheld\\\midrule
Nested & 400 & .910 & .885 & -- & .910 & .910 & .090 \\
Nested & 800 & .990 & .990 & -- & .980 & .990 & .010 \\
Nested & 1600 & .990 & .990 & -- & .960 & .990 & .010 \\
\addlinespace[2pt]
Repeated & 400 & .635 & .715 & .615 & .607 & .650 & .356 \\
Repeated & 800 & .962 & .960 & .965 & .940 & .964 & .037 \\
Repeated & 1600 & 1.000 & .995 & 1.000 & .940 & 1.000 & .000 \\
\bottomrule\end{tabular}
\end{table}

Classification was accurate once the memberships were recovered (Table~\ref{tab:classes}). For pair 1--3 in the Nested design at $n=800$, the procedure classified the first slope as nonzero, the second as zero, and the intercept entry as ambiguous in 99 replicates. This pair was ineligible for the graph in all 100 replicates. In the Repeated design at the same sample size, 386 of 400 ambiguous slope entries were classified correctly and the remaining 14 were withheld. At $n=400$, errors in the memberships often prevented a decision.

Section S3 adds a design in which a third covariate violates the rank condition, as allowed by Remark~\ref{rem:subset}. There a slope close to its cutoff was often missed, which made ambiguous changes appear certain even when the memberships were correct.

\subsection{Graph Selection on Identified Directions}
The second study concerns the graph on identified directions. It asks how accurately changing and intercept edges are selected, and what the joint likelihood step and its penalties contribute. The \emph{Pairs} design has ten Gaussian factors, dense loadings on 30 measurements, and independent measurement noise of variance $.10$. The ten factors have distinct two-element memberships among five covariates. Since no membership contains another, all ten loading lines are identified. Each covariate changes two disjoint pairs among its four factors by $\pm.75$. The intercept has unit diagonal and a random matching with coefficients $\pm.20$. The covariates vary together as $X_h=.45\tanh(\zeta_h+.6\zeta_0)$ for independent standard normal draws $\zeta_0,\ldots,\zeta_5$.

We compared the two-step estimator of Section~\ref{sec:free}, labeled Joint, with its first step alone (Sequential) and with a likelihood fit that holds memberships estimated from ranks fixed (Fixed). Two further methods, promax and varimax, choose factor directions by rotating the estimated loadings. An oracle method uses the generating directions but still estimates the precision coefficients from sample moments. We also considered the graphical regression of \citet{zhangli}, which has the same linear form for the precision matrix but requires the variables to be observed. We therefore applied it to factor scores computed from the promax loadings (Promax+ZL) and, as a best case, from the generating loadings (Oracle+ZL).

\begin{figure}[htbp]\centering
\includegraphics[width=\linewidth]{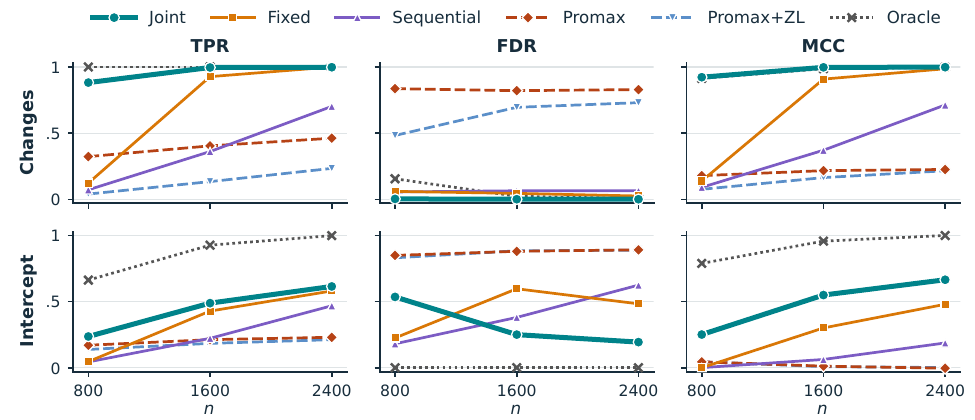}
\spacingset{1}
\caption{Selection of changing edges (top) and intercept edges (bottom) in the Pairs design. Joint is the two-step estimator, and Sequential is its first step alone. Fixed holds the memberships fixed during likelihood refinement. Oracle uses the generating loading directions. Promax+ZL applies the graphical regression of \citet{zhangli} to factor scores from the promax loadings.}\label{fig:pairs}
\figalt{Six panels show the true positive rate, false discovery rate, and Matthews correlation coefficient against sample sizes 800, 1600, and 2400. For changes, Joint is close to Oracle at every sample size, Fixed catches up by 2400, Sequential rises but stays lower, and Promax and Promax+ZL stay below .25 in Matthews correlation coefficient. For intercept edges, Joint has the highest Matthews correlation coefficient after Oracle at every sample size.}
\end{figure}

For graph scoring only, we matched loading columns by maximum total absolute cosine. We scored changes and intercept edges separately, counting unreported entries as unselected. We report the mean true positive rate (TPR), the mean false discovery proportion as an estimate of the false discovery rate (FDR), and the mean Matthews correlation coefficient (MCC). Section S4 gives details of the designs and comparators and the numerical values, including those for varimax and Oracle+ZL, which Figure~\ref{fig:pairs} omits.

At $n=800$, fixing estimated memberships missed most changes, whereas the joint fit recovered over four fifths with few false discoveries (Figure~\ref{fig:pairs}). By $n=2400$ the two procedures had similar MCC for changes. The first step alone improved with the sample size but remained well below the two-step estimator. Intercept edges remained harder to recover. Even with the generating directions, the moment estimates produced more false discoveries for changes than the penalized fit at the smallest sample size.

The comparison with graphical regression separates the two parts of the problem. Given scores from the generating loadings and the same cutoffs as the other methods, it recovered the changes accurately, with an MCC of at least $.982$ at every sample size. Given scores from the promax loadings, its MCC never exceeded $.216$. The main difficulty in this design is therefore to find the factor directions, which our method estimates from the way the precision changes with the covariates.

The entry penalty contributed most to these results. In the Pairs design at $n=800$, removing it reduced the MCC for changes from $.923$ to $.381$. Removing the row penalty lowered this MCC in all five designs with changing edges at $n=1600$ and $n=2400$, by up to $.098$, but not consistently at $n=800$ (Section S5). 

\section{Real Data Illustration}\label{sec:pan}
We illustrate the method with gene expression data from The Cancer Genome Atlas (TCGA). Genes in the same pathway tend to be expressed together, so we treat their expression levels as noisy measurements of a few latent factors that summarize pathway activity. Tumors that arise in different tissues have markedly different molecular profiles \citep{hoadley2018}. We ask whether the associations among the latent factors also differ.

Our main example compares 2599 primary tumors from eight cohorts, one for each tumor type. The covariates are seven indicators of tumor type, with colorectal tumors as the reference. The intercept $H_0$ thus describes the latent graph of colorectal tumors, and each slope $H_h$ is the difference in latent precision between another tumor type and colorectal tumors.

\begin{figure}[htbp]\centering
\includegraphics[width=.95\linewidth]{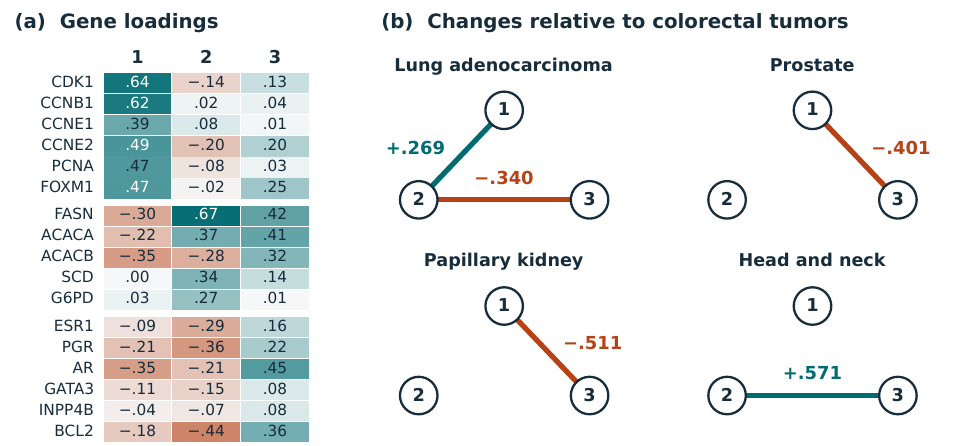}
\caption{Gene loadings and selected changes in off-diagonal precision entries. Each line in (b) denotes a selected difference from the colorectal reference for the two factors it joins. The three remaining contrasts had no selected edge changes. The colorectal graph contained all three edges.}\label{fig:pan}
\figalt{The three loading columns have their largest absolute entries at CDK1, FASN, and AR. Relative to colorectal tumors, edge 1--3 decreases in prostate and papillary kidney tumors. Edge 2--3 decreases in lung adenocarcinoma and increases in head and neck tumors. Edge 1--2 increases in lung adenocarcinoma.}
\end{figure}

The measurements are 17 genes in three groups: six cell cycle genes, five genes encoding enzymes of lipid synthesis, and six hormone signaling genes (Figure~\ref{fig:pan}). The cell cycle and hormone signaling groups are based on protein sets used to score these pathways in TCGA tumors \citep{akbani2014}. We centered log expression within each cohort, so that differences in mean expression do not enter the comparison, and scaled each gene by its pooled within-cohort standard deviation. We then fitted the model of Section~\ref{sec:free} with three latent factors. We allowed each of the 17 genes to load on all three factors. We numbered the factors by their largest absolute loadings, on CDK1, FASN, and AR, respectively, and oriented these loadings to be positive. The other loadings show why a single gene can be a poor proxy for a factor. For example, FASN also loaded appreciably on factor 3 (Figure~\ref{fig:pan}).

Three contrasts explain how the method distinguished the factors. The estimated active rows were $\{1,2\}$ for thyroid, $\{1,3\}$ for bladder, and $\{2,3\}$ for head and neck tumors. For any pair, one contrast affected just the first member of the pair and another affected just the second. The three memberships were therefore incomparable. Although neither the thyroid nor the bladder contrast had a selected off-diagonal change, their diagonal changes helped distinguish the factors.

The fit selected five of the 21 possible changes across the seven contrasts and three pairs. Prostate and papillary kidney tumors shared a decrease in the precision entry for edge 1--3, by $.401$ and $.511$, respectively. Edge 2--3 changed in opposite directions in lung adenocarcinoma and head and neck tumors. Its fitted partial correlation was $.190$ in colorectal tumors, $.555$ in lung adenocarcinoma, and $-.389$ in head and neck tumors. Lung adenocarcinoma also showed a change of $.269$ on edge 1--2, just above its cutoff $\lambda_{h,n}=.252$ (Section~\ref{sec:free}; Table S8 lists the cutoffs for all cohorts).

A second set of cohorts shows what can be reported when no loading line is identified. We compared endometrial ($E$), ovarian ($O$), and cervical ($C$) tumors with breast tumors in 1670 tumors, using 16 genes and three latent factors. The fitted memberships were $\widehat I_1=\widehat I_2=\{O,C\}$ and $\widehat I_3=\{E,O,C\}$. The first two loading columns can mix freely, and any linear combination of them can be added to the third, so the graph omits all three pairs. The entrywise classification of Corollary~\ref{cor:status} is still informative. Since every pair includes a repeated membership, a slope can only be classified as zero or ambiguous. For endometrial tumors, the only entry above the cutoff was the diagonal entry of factor 3, which enters none of the relevant rectangles, and all three off-diagonal changes were classified as zero. The ovarian and cervical changes were ambiguous. Section S6 gives the fitted coefficients and further details.

The covariates can also be continuous and vary together. In Section S8, we relate two latent expression patterns, measured by ten estrogen and T-cell genes in 1094 primary breast tumors, to four continuous molecular markers, among which  EPCAM changed the edge between the two factors.

\section{Discussion}
We have studied graphical models for latent variables whose precision matrix varies with covariates. The sets of covariates that affect each latent variable can be recovered from the ranks of the precision changes, and they determine which features of the latent graph are identified. Even when the graph itself is not fully identified, the data can still show which covariates change a given edge. We proposed a two-step estimator that learns these sets and the changing edges jointly, and illustrated it with simulations and tumor gene expression data.

The method has several limitations. In the simulations, intercept edges were harder to recover than changes, as memberships constrain only the slopes. One missed coefficient in a rectangle can make an ambiguous change appear determined. The theory assumes fixed dimensions and signals, and provides neither uniform guarantees for weak signals nor finite-sample control of the false discovery rate.

We also fixed the four penalty weights rather than tuning them to each data set. Changing one weight at a time by 10\% or 20\% in the carcinoma and breast marker analyses preserved every selected change, although one colorectal edge was lost in some refits (Section S9). The weights could instead be chosen by cross-validating the Gaussian log likelihood, but the held-out likelihood cannot distinguish equivalent representations and may favor too many edges. We leave data-driven tuning to future work.

\setlength{\bibsep}{0pt}
\bibliographystyle{agsm}
\bibliography{graphwide}

\clearpage
\setcounter{section}{0}
\setcounter{table}{0}
\setcounter{figure}{0}
\setcounter{equation}{0}
\renewcommand{\thesection}{S\arabic{section}}
\renewcommand{\thetable}{S\arabic{table}}
\renewcommand{\thefigure}{S\arabic{figure}}
\renewcommand{\theequation}{S\arabic{equation}}
\renewcommand{\theHequation}{sup.\arabic{equation}}
\renewcommand{\theHsection}{sup.\arabic{section}}
\renewcommand{\theHtable}{sup.\arabic{table}}
\renewcommand{\theHfigure}{sup.\arabic{figure}}
\pdfbookmark[0]{Supplementary material}{supplement}
\begin{center}\Large\bfseries Supplementary material\end{center}

\section{Identifiability Conditions and Proofs}
This section illustrates the identifiability conditions and proves the results in the main paper, whose notation and numbering we use. The proofs are written for the setting of Remark 1, in which the coverage and rank conditions are imposed on a subset $\mathcal J$ of designated covariates. The statements in the main paper are the case $\mathcal J=\{1,\ldots,d\}$, and Steps~2 and~3 of Section 2.2 apply verbatim with $\mathcal J$ in place of $\{1,\ldots,d\}$.

\subsection{Illustration of the Conditions}
\begin{figure}[htbp]\centering
\includegraphics[width=\linewidth]{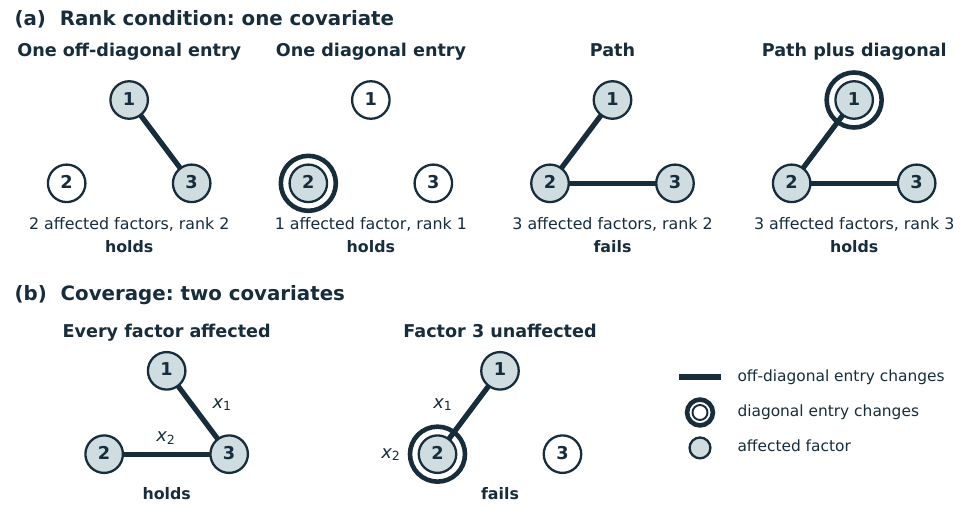}
\caption{Rank and coverage conditions for three factors. A line joins two factors whose off-diagonal precision entry changes with the covariate, a ring marks a changing diagonal entry, and shaded factors are affected. In (b) each change is labeled by the covariate that produces it.}\label{fig:conditions}
\figalt{Panel (a) shows four slopes for a single covariate. A single off-diagonal change and a single diagonal change satisfy the rank condition. A path of two off-diagonal changes has three affected factors but rank two and violates it. Adding a change in the diagonal entry of factor 1 to the path gives rank three and satisfies it. Panel (b) shows two pairs of covariates. In the first pair, the covariates change the entries for factors 1 and 3 and for factors 2 and 3, so all three factors are affected. In the second pair, they change the entry for factors 1 and 2 and the diagonal entry of factor 2, leaving factor 3 unaffected.}
\end{figure}

Figure~\ref{fig:conditions}(a) illustrates the rank condition, which concerns one covariate at a time. It ensures that the rank of a slope, which the measurements can reveal, equals the number of factors that the covariate affects. For example, a slope with a single changing off-diagonal entry and zero diagonal has two affected factors and rank two, and a slope with a single changing diagonal entry has one affected factor and rank one; both satisfy the rank condition. The condition fails when only the two entries on the path 1--2--3 change. Rows 1 and 3 of the slope are then proportional, giving three affected factors but rank two. If the diagonal entry of factor 1 also changes, the three rows become linearly independent, which restores the rank condition, but a change in the diagonal entry of factor 2 instead would leave rows 1 and 3 proportional.

Figure~\ref{fig:conditions}(b) illustrates the coverage condition, which concerns the covariates together. It holds, for example, when one covariate changes the entry for factors 1 and 3 and another changes the entry for factors 2 and 3, since the active sets $\{1,3\}$ and $\{2,3\}$ contain every factor. It fails when one covariate changes the entry for factors 1 and 2 and the other changes only the diagonal entry of factor 2, leaving factor 3 unaffected. A multiple of the loading column of factor 3 could then be added to any other column without changing any active set, and the covariates could not separate the remaining factors from it.

\subsection{Conditions on a Subset of Covariates}
This section gives the details of Remark 1. Suppose that the coverage and rank conditions hold for a subset $\mathcal J\subseteq\{1,\ldots,d\}$ of designated covariates, chosen in advance, and let $I_j=\{h\in\mathcal J:j\in S_h\}$. Steps~2 and~3 involve only the slopes on which the conditions are imposed, so Theorem 1 holds with $\{1,\ldots,d\}$ replaced by $\mathcal J$ in the definition of $c(V)$ and in~(5), and the bound on the number of factors in Section S1.5 holds with $d$ replaced by $|\mathcal J|$. The slopes of the other covariates are unrestricted and transform in the same way, $\widetilde H_h=B^\top H_hB$. The later results extend likewise: the criterion of Section 2.3 applies to every slope, the sequential step of Section 3 uses the designated slopes only, and the row penalty in~(7) is summed over $h\in\mathcal J$. This is useful when a covariate may violate the rank condition. For instance, a covariate that changes only the two edges of a three-vertex path, with no diagonal changes, has a slope with three active rows but rank two. It can be kept in the model outside $\mathcal J$, provided that the designated covariates satisfy both conditions.

\subsection{Recovery of the Loading Space}
We prove that $\operatorname{col}[M_1,\ldots,M_d]=\operatorname{col}(\Lambda)$, as used in Step~1 of Section 2.2. Let
\[
 \Omega=\Omega(X),\quad \Sigma=\Omega^{-1},\quad U_h=X_h-EX_h,\quad \bar\Omega=E\Omega,\quad V=\bar\Omega^{-1},\quad N_h=E[U_h\Sigma],
\]
so that $\Omega=\bar\Omega+\sum_hU_hH_h$. Since $E[U_h]=0$,
\begin{equation}
 M_h=E[U_hC(X)]=\Lambda E[U_h\Sigma]\Lambda^\top+E[U_h]\Psi=\Lambda N_h\Lambda^\top. \label{eq:sM}
\end{equation}
We show that
\begin{equation}
 \bigcap_{h=1}^d\ker N_h=\bar\Omega\Bigl(\bigcap_{h=1}^d\ker H_h\Bigr). \label{eq:skernel}
\end{equation}

\emph{Inclusion $\subseteq$.} Let $N_hv=0$ for every $h$, and let $w=Vv$. Taking expectations in $\Omega\Sigma=I$,
\[
 I=\bar\Omega E[\Sigma]+\sum_hH_hN_h
 \quad\Longrightarrow\quad v=\bar\Omega E[\Sigma]v
 \quad\Longrightarrow\quad (E[\Sigma]-V)v=0 .
\]
Moreover,
\[
 E[(\Sigma-V)\Omega(\Sigma-V)]=E[\Sigma]-2V+V\bar\Omega V=E[\Sigma]-V,
\]
and hence
\[
 0=v^\top(E[\Sigma]-V)v=E\|\Omega^{1/2}(\Sigma-V)v\|^2
 \quad\Longrightarrow\quad \Sigma v=w\ \text{ a.s.}
 \quad\Longrightarrow\quad \Omega w=v=\bar\Omega w\ \text{ a.s.}
\]
Therefore $\sum_hU_hH_hw=0$ almost surely, and
\[
 0=E\Bigl\|\sum_hU_hH_hw\Bigr\|^2=\sum_{h,l}\operatorname{cov}(X_h,X_l)\,(H_hw)^\top(H_lw)
 \ \ge\ \lambda_{\min}\{\operatorname{cov}(X)\}\sum_h\|H_hw\|^2 .
\]
Since $\operatorname{cov}(X)$ is nonsingular, $H_hw=0$ for every $h$, and $v=\bar\Omega w$.

\emph{Inclusion $\supseteq$.} If $H_hw=0$ for every $h$, then
\[
 \Omega w=\bar\Omega w\ \text{ a.s.}
 \quad\Longrightarrow\quad \Sigma\bar\Omega w=w\ \text{ a.s.}
 \quad\Longrightarrow\quad N_h\bar\Omega w=E[U_h]\,w=0 .
\]

\emph{Conclusion.} By the rank and coverage conditions,
\[
 \bigcap_{h=1}^d\ker H_h\subseteq\bigcap_{h\in\mathcal J}\operatorname{span}\{e_j:j\notin S_h\}
 =\operatorname{span}\Bigl\{e_j:j\notin\bigcup_{h\in\mathcal J}S_h\Bigr\}=\{0\}.
\]
With~\eqref{eq:skernel} and the symmetry of $N_h$, this gives
\begin{equation}
 \sum_{h=1}^d\operatorname{col}(N_h)=\Bigl(\bigcap_{h=1}^d\ker N_h\Bigr)^\perp=\mathbb R^q, \label{eq:sspan}
\end{equation}
and, since $\Lambda^\top$ maps $\mathbb R^p$ onto $\mathbb R^q$,
\[
 \operatorname{col}[M_1,\ldots,M_d]=\Lambda\sum_{h=1}^d\operatorname{col}(N_h\Lambda^\top)=\Lambda\sum_{h=1}^d\operatorname{col}(N_h)=\operatorname{col}(\Lambda).
\]
For the noise, $(I-P)\Lambda=0$ gives
\[
 (I-P)C=(I-P)\bigl(\Lambda E[\Sigma]\Lambda^\top+\Psi\bigr)=(I-P)\Psi
 \quad\Longrightarrow\quad e_i^\top(I-P)Ce_i=\psi_i\,e_i^\top(I-P)e_i ,
\]
where $e_i^\top(I-P)e_i=\|(I-P)e_i\|^2>0$ if and only if $e_i\notin\operatorname{col}(\Lambda)$. \hfill$\square$

These steps serve only to extract the signal covariance $\Lambda\Omega(x)^{-1}\Lambda^\top$ from $C(x)$. The rest of the identification argument uses the measurements only through this signal covariance. It therefore applies equally when the signal covariance is obtained in another way, for instance from replicate measurements.

\subsection{Proof of Theorem 1}
\emph{Part (i).} By Step~2 of Section 2.2, the multiplicities are functions of the distribution of $(Y,X)$ through
\[
 K_h\ \longmapsto\ r(T)=\operatorname{rank}[K_h]_{h\in T}\ \longmapsto\ c(V)=q-r(\mathcal J\setminus V)\ \longmapsto\ n(V)=c(V)-\sum_{W\subsetneq V}n(W).
\]

\emph{Part (ii).} Let $N_h=\ker H_h=\operatorname{span}\{e_j:j\notin S_h\}$ for $h\in\mathcal J$. By Step~3, two equivalent representations with matched memberships satisfy $\widetilde\Lambda=\Lambda B$, $\widetilde H_b=B^\top H_bB$, and $BN_h=N_h$ for every $h\in\mathcal J$, and
\begin{align*}
 BN_h\subseteq N_h\ \ \forall h\in\mathcal J
 &\iff B_{ij}=0\ \text{ whenever } i\in S_h,\ j\notin S_h\ \text{ for some } h\in\mathcal J\\
 &\iff B_{ij}=0\ \text{ whenever } I_i\nsubseteq I_j .
\end{align*}
Conversely, let $B$ be invertible with this zero pattern. Then $BN_h=N_h$ by equality of dimensions, and
\[
 \ker(B^\top H_hB)=B^{-1}N_h=N_h,\qquad \operatorname{rank}(B^\top H_hB)=\operatorname{rank}(H_h)=|S_h| ,
\]
so the active sets, the rank condition, and coverage are preserved. The distribution of $(Y,X)$ is unchanged because $\widetilde\Lambda\widetilde Z=\Lambda BB^{-1}Z=\Lambda Z$ for $\widetilde Z=B^{-1}Z$, and
\[
 \operatorname{cov}(\widetilde Z\mid X=x)^{-1}=\{B^{-1}\Omega(x)^{-1}B^{-\top}\}^{-1}=B^\top\Omega(x)B=\widetilde H_0+\sum_{h=1}^dx_h\widetilde H_h .
\]

\emph{Part (iii).} By part (ii), $\widetilde\Lambda e_j=\sum_{i:I_i\subseteq I_j}B_{ij}\Lambda e_i$. If $c(I_j)=1$, then $\widetilde\Lambda e_j=B_{jj}\Lambda e_j$ with $B_{jj}\ne0$. If $c(I_j)>1$, choose $i\ne j$ with $I_i\subseteq I_j$. The matrix $B=I+te_ie_j^\top$ satisfies~(4) and is invertible, and for $t\ne0$
\begin{equation}
 \widetilde\Lambda e_j=\Lambda e_j+t\Lambda e_i\notin\bigcup_{l=1}^q\operatorname{span}(\Lambda e_l), \label{eq:sshear}
\end{equation}
since $\Lambda$ has full column rank. If the lines $j$ and $k$ are both identified, then $Be_j=b_je_j$ and $Be_k=b_ke_k$ with $b_jb_k\ne0$, and for $0\le b\le d$
\[
 \frac{\widetilde H_{b,jk}}{\sqrt{\widetilde H_{0,jj}\widetilde H_{0,kk}}}
 =\frac{b_jb_kH_{b,jk}}{\sqrt{b_j^2H_{0,jj}\,b_k^2H_{0,kk}}}
 =\operatorname{sign}(b_jb_k)\,\frac{H_{b,jk}}{\sqrt{H_{0,jj}H_{0,kk}}} .
\]

\emph{Part (iv).} By part (iii) and~\eqref{eq:sshear},
\[
 \text{all lines identified up to permutation}\iff c(I_j)=1\ \ \forall j\iff I_i\nsubseteq I_j\ \ \forall i\ne j .
\]
In that case $B=\operatorname{diag}(b_1,\ldots,b_q)$ after relabeling, and
\[
 \widetilde\Omega_{jk}(x)=b_jb_k\Omega_{jk}(x),\qquad
 \widetilde\rho_{jk}(x)=-\frac{b_jb_k\Omega_{jk}(x)}{|b_jb_k|\{\Omega_{jj}(x)\Omega_{kk}(x)\}^{1/2}}=\operatorname{sign}(b_jb_k)\,\rho_{jk}(x). \tag*{$\square$}
\]

\subsection{Dimension of the Equivalence Class and Number of Factors}
Column $j$ of $B$ has $c(I_j)$ free entries in~(4), and invertibility is an open condition. After removing the $q$ arbitrary scales, the equivalent loading matrices therefore form a family of dimension
\[
 \sum_{j=1}^q\{c(I_j)-1\}.
\]

By part (iv) of Theorem 1, identification of the whole graph requires pairwise incomparable memberships. The bound of Sperner (1928) then limits the number of factors. Let $\pi$ be a uniform random ordering of the $d$ covariates, and let $\mathcal E_j$ be the event that the first $|I_j|$ covariates in $\pi$ are exactly those in $I_j$. Two initial segments of the same ordering are nested, so the events $\mathcal E_1,\ldots,\mathcal E_q$ are disjoint, and
\[
 1\ \ge\ \sum_{j=1}^qP(\mathcal E_j)=\sum_{j=1}^q\frac{|I_j|!\,(d-|I_j|)!}{d!}=\sum_{j=1}^q\binom{d}{|I_j|}^{-1}\ \ge\ q\binom{d}{\lfloor d/2\rfloor}^{-1},
\]
which gives $q\le\binom{d}{\lfloor d/2\rfloor}$.
Taking all memberships of size $\lfloor d/2\rfloor$ attains the bound when $d\ge2$.

\subsection{Proof of Proposition 1}
Let $\mathcal G$ be the set of invertible matrices satisfying~(4), and for $B\in\mathcal G$ let
\begin{equation}
 g(B)=(B^\top FB)_{jk}=\sum_{i\in D_j}\sum_{l\in D_k}F_{il}B_{ij}B_{lk}. \label{eq:sg}
\end{equation}
Let $G_V=\{i:I_i=V\}$, so that $|G_V|=n(V)$. Ordering the distinct memberships by increasing cardinality makes $B$ block upper triangular, and
\begin{equation}
 \det B=\prod_{V:\,n(V)>0}\det B[G_V,G_V]. \label{eq:sdet}
\end{equation}

\emph{Step 1: $g\equiv0$ on $\mathcal G$ if and only if $F[D_j,D_k]=0$.} Sufficiency is immediate from~\eqref{eq:sg}. For necessity, $j\ne k$ implies that $\{B_{ij}\}_{i\in D_j}$ and $\{B_{lk}\}_{l\in D_k}$ are distinct free entries, so $F_{il}$ is the coefficient of the monomial $B_{ij}B_{lk}$ in the polynomial $g$. Hence
\[
 F[D_j,D_k]\ne0\ \Longrightarrow\ g\cdot\det\not\equiv0\ \Longrightarrow\ g(B)\ne0\ \text{ for some }B\in\mathcal G .
\]
This proves the first case. It remains to determine, for $F[D_j,D_k]\ne0$, when $g(B)=0$ for some $B\in\mathcal G$.

\emph{Step 2: $n(I_j)=n(I_k)=1$.} By~\eqref{eq:sdet}, $B_{jj}B_{kk}\ne0$ for every $B\in\mathcal G$. If $F_{jk}$ is the only nonzero entry of $F[D_j,D_k]$, then
\[
 g(B)=B_{jj}F_{jk}B_{kk}\ne0\qquad\text{for every }B\in\mathcal G .
\]
Otherwise $F_{il}\ne0$ for some $(i,l)\in D_j\times D_k$ with $(i,l)\ne(j,k)$. For $i'\in D_j\setminus\{j\}$ and $l'\in D_k\setminus\{k\}$, the matrix $B=I+s\,e_{i'}e_j^\top+t\,e_{l'}e_k^\top$ satisfies~(4), has $\det B=1$ by~\eqref{eq:sdet}, and gives
\[
 g(B)=F_{jk}+s\,F_{i'k}+t\,F_{jl'}+st\,F_{i'l'} .
\]
A zero is therefore obtained as follows:
\[
\begin{array}{lll}
 F_{i'k}\ne0\ \text{for some }i'\in D_j\setminus\{j\}: & s=-F_{jk}/F_{i'k}, & t=0;\\[2pt]
 F_{jl'}\ne0\ \text{for some }l'\in D_k\setminus\{k\}: & s=0, & t=-F_{jk}/F_{jl'};\\[2pt]
 \text{neither, so that }F_{i'l'}\ne0\ \text{for some }i'\ne j,\ l'\ne k: & s=1, & t=-F_{jk}/F_{i'l'} .
\end{array}
\]

\emph{Step 3: a repeated membership.} For an index set $G$ let $E_G=\operatorname{span}\{e_i:i\in G\}$. Suppose first that $I_j\ne I_k$ and $n(I_j)\ge2$, and let $G=G_{I_j}$. The single equation $u^\top Fe_k=0$ has a solution
\[
 0\ne u\in E_G,\qquad\text{since }\dim E_G=n(I_j)\ge2 .
\]
Let $Be_j=u$, let the other columns of $B$ indexed by $G$ complete $u$ to a basis of $E_G$, and let $Be_l=e_l$ for $l\notin G$. Then $B\in\mathcal G$ by~\eqref{eq:sdet}, and $g(B)=u^\top Fe_k=0$. The case $n(I_k)\ge2$ follows by exchanging $j$ and $k$, since $F$ is symmetric.

Suppose next that $I_j=I_k$, and let $G=G_{I_j}$. If $F[G,G]=0$, then $g(I)=F_{jk}=0$. If $F[G,G]\ne0$, symmetry gives $v\in E_G$ with $v^\top Fv\ne0$, and since $\dim E_G\ge2$ there is
\[
 0\ne w\in E_G\ \text{ with }\ v^\top Fw=0,\qquad w\notin\operatorname{span}(v)\ \text{ because }\ v^\top Fv\ne0 .
\]
Let $Be_j=v$ and $Be_k=w$, let the other columns indexed by $G$ complete $\{v,w\}$ to a basis of $E_G$, and let $Be_l=e_l$ for $l\notin G$. Then $B\in\mathcal G$ and $g(B)=v^\top Fw=0$.

Steps~1 to~3 show that for $F[D_j,D_k]\ne0$ the entry is nonzero in some representation, and that it is zero in some representation except in the case displayed first in Step~2. These are the second and third cases of the proposition. \hfill$\square$

\subsection{Moment Estimates of the Reduced Coefficients}
Let $\mathbf G=E[\phi\phi^\top\otimes W]$ and $\mathbf g=E[\phi]\otimes I_q$, and let $\mathbf K$ be the vertical stack of $K_0,\ldots,K_d$. The linear system of Section 3.1 is $\mathbf G\mathbf K=\mathbf g$.

\emph{Uniqueness.} For $v=(v_0^\top,\ldots,v_d^\top)^\top$ let $w(X)=\sum_b\phi_bv_b$, and let $\kappa>0$ be a lower bound on the eigenvalues of $E(W\mid X)=K(X)^{-1}$ over the support. Then
\begin{align*}
 v^\top\mathbf Gv&=E\bigl[w(X)^\top E(W\mid X)\,w(X)\bigr]\ \ge\ \kappa E\|w(X)\|^2\\
 &=\kappa\sum_{a,b}E(\phi_a\phi_b)\,v_a^\top v_b\ \ge\ \kappa\,\lambda_{\min}\{E(\phi\phi^\top)\}\,\|v\|^2 ,
\end{align*}
and $\lambda_{\min}\{E(\phi\phi^\top)\}>0$ because $\operatorname{cov}(X)$ is nonsingular. Hence $\mathbf G$ is positive definite and $\mathbf K=\mathbf G^{-1}\mathbf g$.

\emph{Rate.} Suppose that the moments used above have finite variances, that the residuals are known or that estimating the conditional mean perturbs their sample averages by $O_p(n^{-1/2})$, and that $\psi_i>.01\,C_{ii}$ for every $i$. Write $M=[M_1,\ldots,M_d]$. In fixed dimensions,
\begin{align*}
 \|\widehat M-M\|_{\rm op}+\|\widehat C-C\|_{\rm op}&=O_p(n^{-1/2}),\\
 \|\widehat P-P\|_{\rm op}\le2\|\widehat M-M\|_{\rm op}/\sigma_q(M)&=O_p(n^{-1/2}),\\
 \widehat\psi_i-\psi_i=\frac{e_i^\top(I-\widehat P)\widehat Ce_i}{e_i^\top(I-\widehat P)e_i}-\frac{e_i^\top(I-P)Ce_i}{e_i^\top(I-P)e_i}&=O_p(n^{-1/2}),
\end{align*}
and the lower bound $.01\,\widehat C_{ii}$ is not attained with probability tending to one. There are orthogonal matrices $O_n$ with $\|\widehat Q-QO_n\|_{\rm op}=O_p(n^{-1/2})$. Replacing $Q$ by $QO_n$ replaces $K_b$ by $O_n^\top K_bO_n$. With $\mathbf G$ and $\mathbf K$ in this basis,
\[
 \|\widehat{\mathbf G}-\mathbf G\|_{\rm op}+\|\widehat{\mathbf g}-\mathbf g\|_{\rm op}=O_p(n^{-1/2}),\qquad
 \widehat{\mathbf G}^{-1}\widehat{\mathbf g}-\mathbf K=\widehat{\mathbf G}^{-1}\bigl\{(\widehat{\mathbf g}-\mathbf g)-(\widehat{\mathbf G}-\mathbf G)\mathbf K\bigr\}=O_p(n^{-1/2}).
\]
Symmetrizing the solutions does not increase the order of the error, and therefore
\[
 \max_{0\le b\le d}\|\widehat K_b-O_n^\top K_bO_n\|_{\rm op}=O_p(n^{-1/2}).
\]

\subsection{Proof of Theorem 2}
The procedure is equivariant under orthogonal changes of the reduced basis, so we take $O_n=I$. Let
\[
 \mathsf T=K_0^{-1/2},\qquad L_h=\mathsf TK_h\mathsf T,\qquad \mathsf L_T=(L_h)_{h\in T}\ \text{stacked vertically},
\]
and let $\widehat{\mathsf T}$, $\widehat L_h$, and $\widehat{\mathsf L}_T$ be their estimates. Since $K\mapsto K^{-1/2}$ is smooth at $K_0\succ0$,
\begin{equation}
 \|\widehat{\mathsf T}-\mathsf T\|_{\rm op}+\max_{T\subseteq\mathcal J}\|\widehat{\mathsf L}_T-\mathsf L_T\|_{\rm op}=O_p(a_n). \label{eq:sstack}
\end{equation}

\emph{Memberships.} Let $\rho>0$ be the smallest positive singular value among all $\mathsf L_T$, $T\subseteq\mathcal J$. By Weyl's inequality and~\eqref{eq:sstack},
\[
 \max_{T,i}|\sigma_i(\widehat{\mathsf L}_T)-\sigma_i(\mathsf L_T)|=O_p(a_n)
 \quad\Longrightarrow\quad
 \begin{cases}
 \sigma_i(\mathsf L_T)=0:&\sigma_i(\widehat{\mathsf L}_T)=O_p(a_n)=o_p(\tau_n),\\
 \sigma_i(\mathsf L_T)>0:&\sigma_i(\widehat{\mathsf L}_T)\ge\rho-O_p(a_n).
 \end{cases}
\]
Since $\tau_n\to0$,
\[
 P\bigl[\#\{i:\sigma_i(\widehat{\mathsf L}_T)\le\tau_n\}=q-r(T)\ \text{ for all }T\subseteq\mathcal J\bigr]\to1 .
\]
The recursion of Section S2 is a deterministic function of these counts and returns $n(V)$ when they are correct. This proves (i).

\emph{Directions.} Let $c(I_j)=1$ and $V=I_j$. Write $\mathsf L=\mathsf L_{\mathcal J\setminus V}$, let $\gamma$ be its unit null vector, and let $\widehat\gamma$ be the unit right singular vector of $\widehat{\mathsf L}$ for its smallest singular value. Then
\begin{align*}
 \rho\,\|(I-\gamma\gamma^\top)\widehat\gamma\|
 &\le\|\mathsf L\widehat\gamma\|\le\|\widehat{\mathsf L}\widehat\gamma\|+\|\widehat{\mathsf L}-\mathsf L\|_{\rm op}\\
 &\le\|\widehat{\mathsf L}\gamma\|+\|\widehat{\mathsf L}-\mathsf L\|_{\rm op}\le2\|\widehat{\mathsf L}-\mathsf L\|_{\rm op}=O_p(a_n),
\end{align*}
so that $\|\widehat\gamma-\gamma\|=O_p(a_n)$ after matching signs. If $\mathcal J\setminus V=\varnothing$, then $q=1$ and there is no error. With $d_j=\mathsf T\gamma$ and $\widehat d_j=\widehat{\mathsf T}\widehat\gamma$,
\[
 \|\widehat d_j-d_j\|=O_p(a_n),\qquad d_j^\top K_0d_j=\gamma^\top\gamma=1 .
\]
Moreover $K_hAe_j=A^{-\top}H_he_j=0$ for $h\in\mathcal J\setminus V$, and $(Ae_j)^\top K_0(Ae_j)=H_{0,jj}$. Hence
\begin{equation}
 d_j=\epsilon_jH_{0,jj}^{-1/2}Ae_j,\qquad\epsilon_j\in\{-1,1\}. \label{eq:sdir}
\end{equation}

\emph{Selection.} For identified lines $j\ne k$, \eqref{eq:sdir} gives, for $0\le b\le d$,
\[
 \widehat G_{b,jk}=\widehat d_j^\top\widehat K_b\widehat d_k=d_j^\top K_bd_k+O_p(a_n)=g_{b,jk}+O_p(a_n),\qquad
 g_{b,jk}=\frac{\epsilon_j\epsilon_kH_{b,jk}}{\sqrt{H_{0,jj}H_{0,kk}}} .
\]
Setting rows and columns outside the inferred active sets to zero has no effect on nonzero $g_{b,jk}$ when the memberships are correct. The same expansion holds for $\sum_bw_b\widehat G_{b,jk}$ with fixed weights $w_b$, in particular at any fixed profile. For each such target $g$ with estimate $\widehat g$,
\begin{align*}
 g=0:&\quad P(|\widehat g|>\lambda_n)=P\{O_p(a_n)>\lambda_n\}\to0,\\
 g\ne0:&\quad P(|\widehat g|\le\lambda_n)\le P(|\widehat g-g|\ge|g|-\lambda_n)\to0,
\end{align*}
since $a_n=o(\lambda_n)$ and $\lambda_n\to0$. A union bound over the finitely many targets proves (ii). If the memberships are pairwise incomparable, all lines are identified by Theorem 1. \hfill$\square$

\subsection{Proofs of Theorem 3 and Corollary 1}
The Gaussian likelihood is used only to fit conditional second moments, and the residuals need not be Gaussian. Let
\[
 L(\theta)=\tfrac12E\bigl\{\log\det C_\theta(X)+\operatorname{tr}[C_\theta(X)^{-1}C(X)]\bigr\},\qquad r_h=\operatorname{rank}(H_h),\qquad r=\sum_{h\in\mathcal J}r_h .
\]

\paragraph{Step 0: regular coordinates.}
Choose a set $J$ of $q$ measurements such that $W=\Lambda_J$ is invertible, and let
\begin{equation}
 T=\Lambda W^{-1},\qquad B_b=W^{-\top}H_bW^{-1},\qquad T_J=I,\qquad C(x)=TB(x)^{-1}T^\top+\Psi, \label{eq:scoord}
\end{equation}
where $B(x)=B_0+\sum_hx_hB_h$. Let $\eta$ collect the free entries of $T$, $(B_b)_{b=0}^d$, and $\Psi$, and let $\eta_*$ be its population value. The set $J$ is used only in the proof.

\emph{Global identification.} Let $\eta$ satisfy $C_\eta(X)=C(X)$ almost surely, without any restriction on the supports of its slopes. Then
\[
 \operatorname{col}(T_*)=\operatorname{col}[M_1,\ldots,M_d]\subseteq\operatorname{col}(T)
 \ \Longrightarrow\ T=T_*D
 \ \Longrightarrow\ I=T_J=D ,
\]
the projection formula gives $\Psi=\Psi_*$, and full column rank of $T$ and nonsingularity of $E(\phi\phi^\top)$ give
\[
 T\{B(X)^{-1}-B_*(X)^{-1}\}T^\top=0\ \Longrightarrow\ B(X)=B_*(X)\ \text{ a.s.}\ \Longrightarrow\ B_b=B_b^*\quad(0\le b\le d).
\]
Hence $\eta=\eta_*$. In terms of $\theta$, every solution of $C_\theta=C$ has the form $(\Lambda B,\Psi,B^\top H_bB)$ with $B$ invertible.

\emph{Positive definite Hessian.} In a direction $\dot\eta$,
\[
 D^2L(\eta_*)[\dot\eta,\dot\eta]=\tfrac12E\|C(X)^{-1/2}\dot C(X)C(X)^{-1/2}\|_F^2,
\]
\[
 \dot C=\dot TB^{-1}T^\top+TB^{-1}\dot T^\top-TB^{-1}\dot BB^{-1}T^\top+\dot\Psi .
\]
Suppose that this vanishes, so that $\dot C(X)=0$ almost surely. With $U_h=X_h-EX_h$, $N_h^*=E[U_hB_*(X)^{-1}]$, and $(I-P)T=0$,
\begin{align*}
 0=(I-P)E[U_h\dot C(X)]=(I-P)\dot TN_h^*T^\top\ \ \forall h
 &\ \Longrightarrow\ (I-P)\dot TN_h^*=0\ \ \forall h\\
 &\ \Longrightarrow\ (I-P)\dot T=0\quad\text{by~\eqref{eq:sspan}}\\
 &\ \Longrightarrow\ \dot T=TD,\ \ 0=\dot T_J=D\ \Longrightarrow\ \dot T=0,\\
 0=e_i^\top(I-P)\dot C(X)e_i=\dot\psi_i\,e_i^\top(I-P)e_i
 &\ \Longrightarrow\ \dot\Psi=0,\\
 0=TB^{-1}\dot B(X)B^{-1}T^\top
 &\ \Longrightarrow\ \dot B(X)=0\ \text{ a.s.}\ \Longrightarrow\ \dot B_b=0\ \ \forall b .
\end{align*}
Hence $D^2L(\eta_*)$ is positive definite.

\paragraph{Step 1: the comparison fit.}
We show that, with probability tending to one, the comparison fit exists and satisfies
\begin{equation}
 F_n(\widetilde\theta)\le\ell_n(\eta_*)+\alpha r\log n+O_p(1). \label{eq:scomp}
\end{equation}

\emph{Construction.} The fit completes a basis one membership at a time, in order of increasing size. For an occurring membership $V$, let $\widehat E_V$ be the estimated common null space of $\widehat K_h$, $h\in\mathcal J\setminus V$, and let $\widehat P_V$ be the projection onto it in the $\widehat K_0$ inner product. The new columns for $V$ form a $\widehat K_0$-orthonormal basis of
\begin{equation}
 \widehat E_V\cap\bigl(\operatorname{span}\{\widehat P_V\widehat d_i:\widehat I_i\subsetneq V\}\bigr)^{\perp_{\widehat K_0}}, \label{eq:scomplete}
\end{equation}
where $\widehat d_i$ are the columns already obtained. If the dimension of~\eqref{eq:scomplete} differs from the estimated multiplicity of $V$, there is no comparison fit. Otherwise, with $\widehat D$ the resulting matrix,
\[
 \widetilde\Lambda=\widehat Q\widehat D,\qquad\widetilde H_b=\widehat D^\top\widehat K_b\widehat D,\qquad\widetilde\Psi=\widehat\Psi .
\]

\emph{Population version.} Let $E_V=\bigcap_{h\in\mathcal J\setminus V}\ker K_h$. By~(5),
\[
 E_V=\operatorname{span}\{Ae_i:I_i\subseteq V\},\qquad E_V^-=\sum_{V'\subsetneq V}E_{V'}=\operatorname{span}\{Ae_i:I_i\subsetneq V\},
\]
\[
 \dim E_V-\dim E_V^-=c(V)-\sum_{V'\subsetneq V}n(V')=n(V).
\]
By induction on $|V|$, the columns chosen for proper subsets of $V$ span $E_V^-$, whatever bases were used, and the columns chosen for $V$ complete them to a basis of $E_V$. The population matrix is therefore $D=AG$ with $G$ invertible and satisfying~(4), and
\begin{equation}
 D^\top K_bD=G^\top H_bG,\qquad K_hDe_i=0\quad(h\in\mathcal J,\ h\notin I_i). \label{eq:spop}
\end{equation}
The matrices $D$ obtained from all choices of orthonormal bases form a compact set $\mathcal D$ of invertible matrices.

\emph{Error.} By (C2) and (C3), the argument for part (i) of Theorem 2 with $a_n=n^{-1/2}$ gives the correct counts with probability tending to one and $\|\widehat P_V-P_V\|_{\rm op}=O_p(n^{-1/2})$. Replacing $K_h$ by $a_hK_h$ does not affect this, since $a_h$ converges to a positive constant. Let $\widehat D_V^-$ and $D_V^-$ collect the columns for proper subsets of $V$. If $\widehat D_V^-=D_V^-+O_p(n^{-1/2})$ for some choice of the population bases, then
\[
 \widehat P_V\widehat D_V^-=P_VD_V^-+O_p(n^{-1/2})=D_V^-+O_p(n^{-1/2}),\qquad
 \inf_{D\in\mathcal D}\sigma_{\min}(D_V^-)>0 ,
\]
so the projection onto~\eqref{eq:scomplete} has error $O_p(n^{-1/2})$, and so do its orthonormal bases after an orthogonal alignment within the group. By induction there are $D_n\in\mathcal D$ with $\widehat D=D_n+O_p(n^{-1/2})$, and by~\eqref{eq:spop}
\begin{equation}
 \widetilde H_b=D_n^\top K_bD_n+O_p(n^{-1/2}),\qquad
 \widetilde H_he_i=O_p(n^{-1/2})\quad(h\in\mathcal J,\ h\notin I_i). \label{eq:srows}
\end{equation}
Compactness of $\mathcal D$ gives $\inf_x\lambda_{\min}\{D_n^\top K(x)D_n\}\ge c>0$ over the convex hull of the support, so the fit is feasible with probability tending to one. Since
\[
 \widetilde\Lambda\Bigl(\widetilde H_0+\sum_hx_h\widetilde H_h\Bigr)^{-1}\widetilde\Lambda^\top=\widehat Q\widehat K(x)^{-1}\widehat Q^\top
\]
does not depend on $\widehat D$, (C2) gives $\widetilde\eta-\eta_*=O_p(n^{-1/2})$.

\emph{Criterion.} By (C1), $\nabla\ell_n(\eta_*)=O_p(\sqrt n)$ and $\nabla^2\ell_n=O_p(n)$ near $\eta_*$, so that
\[
 \ell_n(\widetilde\eta)-\ell_n(\eta_*)=O_p(\sqrt n)\,O_p(n^{-1/2})+O_p(n)\,O_p(n^{-1})=O_p(1).
\]
Since $ns_h^2$ converges in probability to a positive constant, \eqref{eq:srows} gives
\[
 \alpha\log\Bigl(1+\frac{\|\widetilde H_he_i\|^2}{2s_h^2}\Bigr)=
 \begin{cases}
 \alpha\log n+O_p(1),&h\in I_i,\\
 O_p(1),&h\in\mathcal J\setminus I_i,
 \end{cases}
 \qquad\sum_{i=1}^q|I_i|=\sum_{h\in\mathcal J}|S_h|=r .
\]
These orders are uniform over $\mathcal D$, since $\operatorname{rank}(G^\top H_hG)=|S_h|$ makes every active row nonzero for each $D=AG\in\mathcal D$. With $B_n(\widetilde\theta)=O_p(1)$, this proves~\eqref{eq:scomp}. By (C4),
\begin{equation}
 F_n(\widehat\theta)\le\ell_n(\eta_*)+\alpha r\log n+O_p(1). \label{eq:sbound}
\end{equation}

\paragraph{A sufficient check for condition (C5).}
Let $M_n(\theta)$ be the maximum of
\begin{gather*}
 1,\quad\|\Lambda\|_{\rm op},\quad\sigma_{\min}(\Lambda)^{-1},\quad\max_i\psi_i,\quad(\min_i\psi_i)^{-1},\\
 \max_{0\le b\le d}\|H_b\|_F,\quad\Bigl\{\min_{x\in\{0,X_1,\ldots,X_n\}}\lambda_{\min}(\Omega(x))\Bigr\}^{-1},
\end{gather*}
with $M_n=\infty$ if a required lower bound is not positive. Suppose that we reject an optimized fit with $M_n(\theta)>2M_n(\widetilde\theta)$ and use the comparison fit instead. Any fixed constant above one can replace the factor two. By Step~1 there is a finite $A$ with
\[
 P\{M_n(\widetilde\theta)\le A\}\to1\quad\Longrightarrow\quad P\{M_n(\widehat\theta)\le2A\}\to1 .
\]
Let $\mathcal X$ be the compact support of $X$. For every $\varepsilon>0$, $\mathcal X$ is covered by finitely many balls of radius $\varepsilon/2$ centered in $\mathcal X$, each with positive probability, so
\[
 \rho_n=\sup_{x\in\mathcal X}\min_{i\le n}\|x-X_i\|\to_p0 .
\]
On the event $M_n(\widehat\theta)\le2A$, $\|\widehat\Omega(x)-\widehat\Omega(x')\|_{\rm op}\le\sum_h|x_h-x_h'|\,\|\widehat H_h\|_F\le2A\sqrt d\,\|x-x'\|$, and hence
\[
 \inf_{x\in\mathcal X}\lambda_{\min}\{\widehat\Omega(x)\}\ \ge\ (2A)^{-1}-2A\sqrt d\,\rho_n\ \ge\ (4A)^{-1}
\]
with probability tending to one. Together with the other bounds in $M_n$, this gives (C5). In rescaled units the bounds change only by factors that are bounded above and away from zero with probability tending to one.

\paragraph{Step 2: likelihood bound.}
For the eigenvalues $\kappa_1(X),\ldots,\kappa_p(X)$ of the matrix $C_\theta(X)^{-1/2}C(X)C_\theta(X)^{-1/2}$,
\begin{equation}
 L(\theta)-L(\eta_*)=\tfrac12E\sum_{k=1}^p\{\kappa_k(X)-1-\log\kappa_k(X)\}\ \ge\ 0, \label{eq:sKL}
\end{equation}
with equality if and only if $C_\theta(X)=C(X)$ almost surely. On the compact set in (C5), the summands of $\ell_n$ have an integrable envelope proportional to $1+\|Y\|^2$, so that $\sup_\theta|n^{-1}\ell_n(\theta)-L(\theta)|\to_p0$. The penalties are nonnegative, and~\eqref{eq:sbound} gives
\[
 L(\widehat\theta)\le n^{-1}F_n(\widehat\theta)+o_p(1)\le n^{-1}\ell_n(\eta_*)+O_p(n^{-1}\log n)+o_p(1)=L(\eta_*)+o_p(1).
\]
By~\eqref{eq:sKL}, Step~0, and compactness,
\begin{equation}
 L(\widehat\theta)\to_pL(\eta_*),\qquad\widehat\eta\to_p\eta_* . \label{eq:scons}
\end{equation}
The first three derivatives of the summands have envelopes of the same form near $\eta_*$. The uniform law of large numbers for the Hessian and $D^2L(\eta_*)\succ0$ therefore give, for some fixed $c>0$ and with probability tending to one,
\begin{equation}
 \ell_n(\widehat\eta)-\ell_n(\eta_*)\ \ge\ c\,\xi_n^2-Z_n\xi_n,\qquad\xi_n=\sqrt n\,\|\widehat\eta-\eta_*\|,\quad Z_n=O_p(1). \label{eq:squad}
\end{equation}

\paragraph{Step 3: counting rows.}
Let $\varrho_{h(1)}\ge\cdots\ge\varrho_{h(q)}$ be the ordered row norms $\|\widehat H_he_j\|$. Deleting all rows of $\widehat H_h$ except the $r_h-1$ largest gives a matrix of rank at most $r_h-1$, and hence, for $r_h>0$,
\[
 \sigma_{r_h}(\widehat H_h)\le\Bigl(\sum_{k\ge r_h}\varrho_{h(k)}^2\Bigr)^{1/2}\le\sqrt{q-r_h+1}\;\varrho_{h(r_h)} .
\]
Since $\widehat H_h=\widehat W^\top\widehat B_h\widehat W$ with $\widehat W=\widehat\Lambda_J$, where $\widehat B_h\to_pB_h^*$ has limiting rank $r_h$ and $\sigma_{\min}(\widehat W)$ is bounded away from zero by (C5) and~\eqref{eq:scons},
\[
 \sigma_{r_h}(\widehat H_h)\ge\sigma_{\min}(\widehat W)^2\,\sigma_{r_h}(\widehat B_h)\ge c_1>0
 \quad\Longrightarrow\quad\varrho_{h(k)}\ge c_2>0\quad(k\le r_h)
\]
with probability tending to one. The $r$ largest rows, $r_h$ for each $h\in\mathcal J$, therefore cost at least $\alpha r\log n-O_p(1)$. Let
\[
 P_n=\sum_{h\in\mathcal J}\sum_{k>r_h}\log\Bigl(1+\frac{\varrho_{h(k)}^2}{2s_h^2}\Bigr)\ge0 .
\]
Combining~\eqref{eq:sbound}, \eqref{eq:squad}, and $B_n\ge0$,
\[
 c\,\xi_n^2-Z_n\xi_n+\alpha r\log n+\alpha P_n-O_p(1)\ \le\ \alpha r\log n+O_p(1),
\]
and $Z_n\xi_n\le\tfrac c2\xi_n^2+\tfrac1{2c}Z_n^2$ gives
\begin{equation}
 \tfrac c2\,\xi_n^2+\alpha P_n=O_p(1)\quad\Longrightarrow\quad\|\widehat\eta-\eta_*\|=O_p(n^{-1/2}),\quad P_n=O_p(1), \label{eq:srate}
\end{equation}
where the last conclusion uses $\alpha>0$. For $h\in\mathcal J$ and $k>r_h$,
\begin{equation}
 \varrho_{h(k)}^2\le2s_h^2(e^{P_n}-1)=O_p(n^{-1}). \label{eq:ssmall}
\end{equation}
By (C3) the row cutoffs tend to zero more slowly than $n^{-1/2}$. The set $\widehat S_h$ of rows above the cutoff therefore consists of the $r_h$ largest rows, and
\[
 P\bigl(|\widehat S_h|=r_h\ \text{ for all }h\in\mathcal J\bigr)\to1 .
\]

\paragraph{Step 4: matching memberships.}
For a pattern $\mathbf S=(S_h')_{h\in\mathcal J}$ with $|S_h'|=r_h$, let
\[
 m(\mathbf S)=\min_\theta\Bigl\{L(\theta)-L(\eta_*)+\sum_{h\in\mathcal J}\sum_{j\notin S_h'}\|H_he_j\|^2\Bigr\},
\]
with the minimum over the compact set in (C5). If $m(\mathbf S)=0$, a minimizer $\theta^\circ$ satisfies $C_{\theta^\circ}=C$, and by Step~0 its slopes are $H_h^\circ=B^\top H_hB$ with $B$ invertible. Thus
\[
 H_h^\circ e_j=0\ \ (j\notin S_h'),\qquad\operatorname{rank}(H_h^\circ)=r_h=|S_h'| ,
\]
so $S_h'$ is the active set of $H_h^\circ$ and its active block is nonsingular. For every $T\subseteq\mathcal J$,
\[
 \Bigl|\bigcup_{h\in T}S_h'\Bigr|=\operatorname{rank}[H_h^\circ]_{h\in T}=\operatorname{rank}[H_h]_{h\in T}=r(T),
\]
and by part (i) of Theorem 1, $\mathbf S$ has the true multiplicities. Every incorrect pattern therefore has $m(\mathbf S)>0$. For $\widehat{\mathbf S}=(\widehat S_h)$, \eqref{eq:scons} and~\eqref{eq:ssmall} give
\[
 m(\widehat{\mathbf S})\le L(\widehat\theta)-L(\eta_*)+\sum_{h\in\mathcal J}\sum_{k>r_h}\varrho_{h(k)}^2=o_p(1),
\]
\[
 P(\widehat{\mathbf S}\text{ incorrect})\le P\Bigl\{m(\widehat{\mathbf S})\ge\min_{\mathbf S\ \text{incorrect}}m(\mathbf S)\Bigr\}+o(1)\to0 ,
\]
since there are finitely many patterns. This proves the claim about memberships. From here on we work on the event of correct recovery and relabel the factors accordingly.

\paragraph{Step 5: a common alignment.}
Let $W_*=\Lambda_J$, $\widehat W=\widehat\Lambda_J$, and $L_n=W_*^{-1}\widehat W$, so that $\|L_n\|_F+\|L_n^{-1}\|_F=O_p(1)$. By~\eqref{eq:scoord} and~\eqref{eq:srate},
\begin{equation}
\begin{aligned}
 \widehat\Lambda&=\widehat T\widehat W=T_*W_*L_n+O_p(n^{-1/2})=\Lambda L_n+O_p(n^{-1/2}),\\
 \widehat H_b&=\widehat W^\top\widehat B_b\widehat W=L_n^\top W_*^\top B_b^*W_*L_n+O_p(n^{-1/2})=L_n^\top H_bL_n+O_p(n^{-1/2}).
\end{aligned} \label{eq:sL}
\end{equation}

\emph{Forbidden entries.} Let $I_i\nsubseteq I_j$ and choose $h\in I_i\setminus I_j$, so that $i\in S_h$ and $j\notin S_h$. By~\eqref{eq:sL} and~\eqref{eq:ssmall},
\[
 H_hL_ne_j=L_n^{-\top}\widehat H_he_j+O_p(n^{-1/2})=O_p(n^{-1/2}),
\]
\[
 (L_ne_j)[S_h]=H_h[S_h,S_h]^{-1}(H_hL_ne_j)[S_h]=O_p(n^{-1/2})
 \quad\Longrightarrow\quad (L_n)_{ij}=O_p(n^{-1/2}).
\]

\emph{Normalization.} Let $L_n^\circ$ be $L_n$ with its forbidden entries set to zero, and let
\[
 G_n=L_n^\circ\operatorname{diag}(\nu_1,\ldots,\nu_q)^{-1/2},\qquad\nu_j=(L_n^\circ e_j)^\top H_0(L_n^\circ e_j).
\]
Since $L_n^\circ=L_n+O_p(n^{-1/2})$ and $\widehat H_{0,jj}=1$,
\begin{gather*}
 \nu_j=(L_n^\top H_0L_n)_{jj}+O_p(n^{-1/2})=\widehat H_{0,jj}+O_p(n^{-1/2})=1+O_p(n^{-1/2}),\\
 G_n=L_n+O_p(n^{-1/2}).
\end{gather*}
Thus $G_n\in\mathcal G$ with probability tending to one, $\operatorname{diag}(G_n^\top H_0G_n)=\mathbf 1$, and $\|G_n\|_F+\|G_n^{-1}\|_F=O_p(1)$. On the complementary event we set $G_n=I$. Substituting $L_n=G_n+O_p(n^{-1/2})$ in~\eqref{eq:sL} and using~\eqref{eq:srate} for $\widehat\Psi$ gives~(8).

\emph{Selection.} If line $j$ is identified, $G_ne_j$ has a single nonzero entry, and $H_{0,jj}=1$ gives $G_ne_j=\epsilon_je_j$ with $\epsilon_j\in\{-1,1\}$. For identified lines $j\ne k$,
\[
 \widehat H_{b,jk}=(G_ne_j)^\top H_b(G_ne_k)+O_p(n^{-1/2})=\epsilon_j\epsilon_kH_{b,jk}+O_p(n^{-1/2})\qquad(0\le b\le d),
\]
with the same signs for every $b$. By (C3), $P(|\widehat H_{b,jk}|>\lambda_{b,n})\to\mathbf 1\{H_{b,jk}\ne0\}$, and a union bound over the finitely many entries completes the proof of Theorem 3. \hfill$\square$

\paragraph{Proof of Corollary 1.}
On the event of correct recovery, $\widehat D_j=D_j$ and $\widehat m_j=n(I_j)$. Call an index set $A$ \emph{closed} if $i\in A$ and $I_l\subseteq I_i$ imply $l\in A$. For closed $A$ and $l\notin A$, $i\in A$, we have $I_l\nsubseteq I_i$, so that
\[
 G_n[A^c,A]=0,\qquad G_n^{-1}[A,A]=G_n[A,A]^{-1} .
\]
For closed $A$ and $A'$, Theorem 3 therefore gives
\begin{equation}
 \widehat F[A,A']=V_n+O_p(n^{-1/2}),\qquad V_n=G_n[A,A]^\top F[A,A']\,G_n[A',A'] . \label{eq:srect}
\end{equation}
If $F[A,A']=0$, then $V_n=0$. If $F[A,A']\ne0$, then $F[A,A']=G_n[A,A]^{-\top}V_nG_n[A',A']^{-1}$, and
\[
 \max_{i\in A,\,l\in A'}|V_{n,il}|\ \ge\ \frac{\|V_n\|_F}{\sqrt{|A||A'|}}\ \ge\ \frac{\|F[A,A']\|_F}{\sqrt{|A||A'|}\;\|G_n^{-1}\|_{\rm op}^2} ,
\]
which is bounded away from zero in probability. Since $\delta_n\to0$ and $\sqrt n\,\delta_n\to\infty$,
\begin{equation}
 P\Bigl(\max_{i\in A,\,l\in A'}|\widehat F_{il}|>\delta_n\Bigr)\to\mathbf 1\{F[A,A']\ne0\}, \label{eq:smark}
\end{equation}
where an empty rectangle contains no marks.

The sets $D_j$ and $D_k$ are closed. If $n(I_j)=1$, then $D_j^-=D_j\setminus\{j\}$ is closed as well, because $I_l\subseteq I_i\subsetneq I_j$ implies $l\in D_j$ and $l\ne j$. Applying~\eqref{eq:smark} to the rectangles below gives, with probability tending to one,
\begin{align*}
 \mathcal M_{jk}(F)=\varnothing&\iff F[D_j,D_k]=0,\\
 \mathcal M_{jk}(F)=\{(j,k)\}&\iff F[D_j^-,D_k]=0,\ \ F[D_j,D_k^-]=0,\ \ F[D_j,D_k]\ne0\\
 &\iff F_{jk}\ \text{is the only nonzero entry of }F[D_j,D_k],
\end{align*}
where the second statement is for $n(I_j)=n(I_k)=1$. These are the first two cases of Proposition 1, and the remaining possibilities, including a repeated membership with $F[D_j,D_k]\ne0$, are its third case. A union bound over the finitely many pairs, rectangles, and contrasts completes the proof. \hfill$\square$

\section{Implementation of the Estimator}
\paragraph{Sequential recovery of memberships.}
This paragraph and the next two give the details of the sequential procedure in Section 3.2. The construction follows Chakrabarty and Huang (2015), with factors that share a membership treated as a single element weighted by its multiplicity.
Fix an ordering of the $d$ covariates and let $J_t$ contain the first $t$. After $t$ covariates, we group the factors by their memberships so far and record
\[
 n_t(V)=\#\{j:I_j\cap J_t=V\},\qquad \mathcal V_t=\{V:n_t(V)>0\},\qquad n_0(\varnothing)=q.
\]
The next covariate $h$ splits each group $V\in\mathcal V_t$ into the factors that it affects and those that it does not. Let $b(V)=\#\{j:I_j\cap J_t=V,\ h\notin I_j\}$ count the latter. A factor is affected by none of the covariates in $(J_t\setminus V)\cup\{h\}$ exactly when it is unaffected by $h$ and its current membership is contained in $V$. By~(3),
\[
 q-r\bigl((J_t\setminus V)\cup\{h\}\bigr)=\sum_{\substack{W\in\mathcal V_t\\ W\subseteq V}}b(W),
\]
which gives the recursion
\[
 b(V)=q-r\bigl((J_t\setminus V)\cup\{h\}\bigr)
            -\sum_{\substack{W\in\mathcal V_t\\ W\subsetneq V}} b(W),
\]
evaluated in increasing order of $|V|$. The two parts of group $V$ have multiplicities
\[
 n_{t+1}(V)=b(V),\qquad n_{t+1}(V\cup\{h\})=n_t(V)-b(V),
\]
and a zero count produces no group at the next step. After the last covariate, $n_d(V)$ is the multiplicity $n(V)$ of Section 2, even under nesting or repetition. Since $\sum_{V\in\mathcal V_t}n_t(V)=q$, there are at most $q$ groups at each step. The recursion therefore uses at most $dq$ rank evaluations and never needs a list of all covariate subsets.

\paragraph{Estimating the counts.}
The recursion requires $q-r(T)$, the number of factors affected by none of the covariates in $T$. This is the dimension of the common null space of their slopes. For nonempty $T$, we stack the whitened slopes $L_i$, $i\in T$, vertically and estimate $q-r(T)$ by the number of singular values of the stack that are at most $\tau_n$. For each group we keep the stack of slopes for the covariates that leave it unaffected. When the group splits, we append $L_h$ to the stack for the unaffected subgroup and leave the other stack unchanged. The final stack for $V$ thus contains exactly the slopes indexed by covariates outside $V$, and its estimated nullity is
\[
 \widehat c(V)=\sum_{W\in\mathcal V_d,\,W\subseteq V}n_d(W).
\]
A negative count or a positive final count for the empty membership contradicts the model, in which case we withhold the fit. Each stack has at most $dq$ rows and $q$ columns, giving an arithmetic cost of $O(d^2q^4)$ for the decompositions.

\paragraph{Estimating loading directions.}
By~(5), the null space of the final stack for $V$ estimates, in whitened coordinates, the span of the loading columns with memberships contained in $V$. When $\widehat c(V)=1$ this is a single direction. Let $\gamma_V$ be the unit right singular vector for the smallest singular value of the stack, with $\gamma_V=1$ for an empty stack of width one. Then
\[
 d_V=\widehat T\gamma_V
\]
estimates the corresponding direction in reduced coordinates, and $\widehat Qd_V$ estimates the loading line. The matrix $D$ collects the $d_V$ as columns. If these columns are linearly dependent, we withhold the estimated lines. When $\widehat c(V)>1$, the images under $\widehat Q\widehat T$ of the right singular vectors with singular values at most $\tau_n$ instead estimate the subspace in~(5).

\paragraph{Units.}
The penalties and thresholds treat all slopes alike, so the covariates must be on comparable scales. Let $a_h=(\sqrt n\,s_h)^{-1}$, the residual root mean square from regressing $X_h$ on an intercept and the other covariates. We replace $X_h$ and $H_h$ by $X_h/a_h$ and $a_h H_h$, which leaves $\Omega(x)$ and the reference profile unchanged. A change of units then leaves both the objective and the decisions unchanged, and indicators become comparable with continuous covariates. For mutually exclusive indicators with reference group size $n_0$ and comparison group size $n_h$, the identity $s_h^2=n_0^{-1}+n_h^{-1}$ makes the dependence on both sample sizes explicit.

\paragraph{Comparison fit.}
For the comparison fit, we run the sequential procedure on the rescaled slopes at rank threshold $.80t_n$, where $t_n=n^{-1/4}$, to estimate the subspaces in~(5). Section 3 retained only the identified lines, but the likelihood requires all $q$ columns. We therefore complete the estimated directions to a basis $D$ and set
\[
 \widetilde\Lambda=\widehat QD,\qquad
 \widetilde H_b=D^\top\widehat K_bD,\qquad
 \widetilde\Psi=\widehat\Psi_{\rm initial}.
\]
The columns of $D$ have unit norm in the $\widehat K_0$ metric. A membership shared by several factors contributes one basis vector per factor even when no individual line is identified (Section S1).

\paragraph{Objective and initial estimates.}
The objective in Section 4 penalizes whole rows to estimate memberships and individual entries to estimate edges. For computation the rescaled design gives $s_h^2=1/n$ for each slope, and all starting values and rank decisions below use this design.

The initial estimates are the moment estimates of Section 3: the loading space from the leading singular vectors of the covariate-weighted second moments, the noise variances from the projection formula with the lower bound of $.01\,\widehat C_{ii}$, and the reduced coefficients from the sample moment system.
We allow a numerical fallback for an indefinite corrected system, which uses uncorrected projected second moments for initialization only.

\paragraph{Starting values and optimization.}
The initial loading directions should approximately separate the factors affected by each covariate from the remaining factors. We therefore look for a common rotation that nearly diagonalizes the projections onto the column spaces of the whitened slopes. Let $T_*=\widehat K_0^{-1/2}$. For each $T_*\widehat K_h T_*$, we transform each eigenvalue $s$ to $\kappa^2/(\kappa^2+4)$, where $\kappa=s^2/(q s_h^2)$. This gives smooth approximations to the range projectors. A Jacobi rotation approximately minimizes the total off-diagonal energy of these matrices, starting from the identity and from the eigenvectors of a weighted sum, retaining the better rotation $O$. We set $D=T_*O$, use $\widehat QD$ as the initial loadings, and multiply each nonzero initial slope entry $z$ of $D^\top\widehat K_h D$ by $\max(0,1-2s_h^2/z^2)$. Every slope entry is subsequently free.

The optimizer uses the observed likelihood, log noise variances, and limited-memory BFGS with at most 3000 iterations in total. The routine can stop on a small relative decrease of the objective while the gradient is still large, so we restart it from its last iterate until a run no longer lowers the objective. It checks positive definiteness at the reference profile and at the observed covariates. 

\paragraph{Comparison of objective values.}
We report the optimized fit only if $F_n(\check\theta)\le F_n(\widetilde\theta)$, with the same weights in both. We treat the comparison
fit as unavailable if one of its precision matrices is numerically singular.

\section{Evaluating the Classification of Individual Entries}
We used three designs to study how the pattern of affected factors influences classification. Nested and Repeated are the designs of Section 5.1, and Subset is an additional design. In Nested, the third membership contains both others, and in Repeated, two factors have the same membership. Subset retains the nested memberships but adds a slope that does not satisfy the rank condition. In all three designs, $H_0=I_q$, $p=3q$, and $\Psi=.10I_p$. We drew the loadings as $1.5$ times a random orthonormal frame, independently of the covariates $X_h=.6\tanh(\zeta_h)$, where the $\zeta_h$ are independent standard normal variables. The factors are conditionally centered Gaussian, and the independent measurement errors are Gaussian. With $A_{jk}=e_je_k^\top+e_ke_j^\top$, the slopes were
\[
\begin{array}{lllll}
 & q&H_1&H_2&H_3\\ \hline
\text{Nested}&3&.7 A_{13}&.7 A_{23}&\text{absent}\\
\text{Repeated}&5&.7(A_{13}+A_{45})&.7 A_{23}&.7 A_{45}\\
\text{Subset}&3&.7 A_{13}&.7 A_{23}&.20(A_{12}+A_{23}).
\end{array}
\]
The conditions are imposed on all covariates except the last in Subset, as in Remark 1. The largest absolute row sum of the combined slopes is at most $.96$ throughout these designs, and hence the precision is positive definite.

\begin{table}[htbp]\centering\small
\caption{Slope classifications for 100 data sets at each sample size. Columns four to seven give counts for the joint fit. The last two columns compare the proportions correct with and without the row penalty, using identical decisions after fitting.}\label{tab:confusion}
\begin{tabular}{@{}lrlrrrrrr@{}}\toprule
&& &\multicolumn{4}{c}{Classification}&\multicolumn{2}{c}{Correct}\\
\cmidrule(lr){4-7}\cmidrule(lr){8-9}
Design&$n$&Truth&Zero&Nonzero&Ambig.&Withheld&Joint&No row\\\midrule
Nested & 400 & Zero & 364 & 0 & 0 & 36 & .910 & .950 \\
 &  & Nonzero & 0 & 177 & 5 & 18 & .885 & .930 \\
Nested & 800 & Zero & 396 & 0 & 0 & 4 & .990 & .980 \\
 &  & Nonzero & 0 & 198 & 0 & 2 & .990 & .980 \\
Nested & 1600 & Zero & 396 & 0 & 0 & 4 & .990 & .980 \\
 &  & Nonzero & 0 & 198 & 0 & 2 & .990 & .980 \\
\midrule
Repeated & 400 & Zero & 1524 & 0 & 12 & 864 & .635 & .746 \\
 &  & Nonzero & 1 & 143 & 6 & 50 & .715 & .800 \\
 &  & Ambiguous & 0 & 0 & 246 & 154 & .615 & .735 \\
Repeated & 800 & Zero & 2308 & 0 & 2 & 90 & .962 & .929 \\
 &  & Nonzero & 0 & 192 & 1 & 7 & .960 & .940 \\
 &  & Ambiguous & 0 & 0 & 386 & 14 & .965 & .930 \\
Repeated & 1600 & Zero & 2400 & 0 & 0 & 0 & 1.000 & .993 \\
 &  & Nonzero & 0 & 199 & 1 & 0 & .995 & .985 \\
 &  & Ambiguous & 0 & 0 & 400 & 0 & 1.000 & .995 \\
\midrule
Subset & 400 & Zero & 356 & 0 & 0 & 44 & .890 & .920 \\
 &  & Nonzero & 82 & 180 & 5 & 33 & .600 & .610 \\
 &  & Ambiguous & 154 & 9 & 15 & 22 & .075 & .065 \\
Subset & 800 & Zero & 368 & 0 & 0 & 32 & .920 & .910 \\
 &  & Nonzero & 81 & 192 & 3 & 24 & .640 & .637 \\
 &  & Ambiguous & 151 & 9 & 24 & 16 & .120 & .120 \\
Subset & 1600 & Zero & 400 & 0 & 0 & 0 & 1.000 & .990 \\
 &  & Nonzero & 74 & 226 & 0 & 0 & .753 & .747 \\
 &  & Ambiguous & 121 & 26 & 53 & 0 & .265 & .265 \\
\bottomrule\end{tabular}
\end{table}

For each pair, we evaluated Proposition 1 using the exact generating matrices, including diagonal entries of the relevant rectangles. We matched an estimated membership to its population counterpart only if they occurred equally often. We counted unmatched decisions as withheld. An empty fitted membership or failed fit prevented all assignments. For matched groups, the rectangle and the multiplicity conditions are unchanged by permutations within a group, so the scoring requires no choice of a true orientation within an unidentified subspace.

For Nested and Repeated, the main paper reports accuracy by population class. In Subset, the proportions of intercept entries classified correctly at $n=400$, $800$, and $1600$ were $.880$, $.900$, and $.990$ for the zero class and $.890$, $.920$, and $1.000$ for the ambiguous class.

The Subset experiment separates two sources of error, in the memberships and in the individual entries. Even at $n=1600$, when all memberships were recovered, only 53 of 200 ambiguous slopes were classified correctly, and the other 147 received a definite answer. For $H_3$, the entry at $(1,2)$ is nonzero in all admissible representations, whereas the entries at $(1,3)$ and $(2,3)$ are ambiguous because their rectangles also include an off-diagonal path coefficient outside the position of interest. At $n=1600$, the typical entry cutoff is about $.21$, close to the magnitude $.20$ of that coefficient. Missing that coefficient can make an ambiguous change appear certain even when the memberships are correct.

\paragraph{A small departure from a zero row.}
We reused the 100 Nested samples at $n=800$, holding the loadings and underlying normal draws fixed, and added $\varepsilon e_2e_2^\top$ to $H_1$. For positive $\varepsilon$, the first slope has full rank and the second and third memberships coincide. Thus the first slope for pair 1--3 becomes ambiguous. The frequency of estimating the correct multiset of memberships was
\[
\begin{array}{lrrrrrr}
\varepsilon&0&.02&.10&.20&.40&.70\\ \hline
\text{Correct out of 100}&99&1&1&4&37&89 .
\end{array}
\]
At $\varepsilon=.10$, the fitted first slope still had only two active rows in 99 replicates. Hence a row with a small coefficient can be difficult to distinguish from a zero row at this sample size. Theorem 3 concerns fixed slopes as the sample size grows.

\section{Scoring and Comparison Methods}\label{sec:score}
In Section S3, we matched factors by membership. In the graph simulations, all loading directions are identified, so we can match them directly. For scoring only, we match the fitted columns to the generating columns by maximizing total absolute cosine over one-to-one assignments. For the joint fit, we match all columns and then withhold decisions for unresolved pairs. For a method returning a subset of fitted columns, we match the available columns. Unreported entries are counted as unselected. Each replicate contributes $d\binom q2$ slope decisions and $\binom q2$ intercept decisions.
For true positives $T$, false positives $F$, true negatives $N$, and false negatives $M$, the true positive rate (TPR), false discovery proportion, and MCC for each replicate are, respectively,
\[
 \frac{T}{T+M},\qquad \frac{F}{\max(1,T+F)},\qquad
 \frac{TN-FM}{\sqrt{(T+F)(T+M)(N+F)(N+M)}}.
\]
If true changes exist, an empty fit contributes zero to each score and we assign zero to an undefined MCC. Under diagonal changes alone, changing-edge TPR and MCC are undefined. We estimate the false discovery rate (FDR) by averaging the false discovery proportion over all replicates. 

\paragraph{Generating the graphs.}
Each factor is affected by two covariates. In Pairs, Four, Eight, and Pure, we use the first $q$ pairs in lexicographic order among five covariates. Unless stated otherwise, $q=10$, $p=3q$, and the loadings are $1.5$ times a random orthonormal frame. Each frame is obtained by orthogonalizing a matrix of independent standard normal entries. With $H_0$ and $X$ as in Section 5.2, each Pairs slope matches the four active indices uniformly in two pairs, and assigns independent random signs to the two coefficients of magnitude $.75$. In Pure, each measurement loads on a single factor. This design replaces the loading matrix by three stacked copies of $1.5I_q/\sqrt3$. Eight uses $q=8$, with any unmatched active index receiving a diagonal change of $.75$. In Four, a random ordering of the four active indices gives the block
\[
 .75\begin{pmatrix}0&R\\R^\top&0\end{pmatrix},\qquad
 R=\begin{pmatrix}\cos(\pi/5)&-\sin(\pi/5)\\ \sin(\pi/5)&\cos(\pi/5)\end{pmatrix}.
\]
These slopes have the same nonzero singular values as those of Pairs.

Triangle and Null use $q=9$, $p=27$, and six covariates generated as in Pairs. Memberships are $\{i,j\}$ for $1\le i\le3$ and $4\le j\le6$. The unit-diagonal intercept has a random cycle with independent edge signs and magnitudes $.12$. Each active block is $\pm.75(I_3-2vv^\top/3)$ in Triangle and $\pm.75\operatorname{diag}(v)$ in Null, where the entries of $v$ and the overall signs are independent random signs. We postmultiply the scaled random frame by $I_q+.25P$ for a cyclic shift $P$ and draw independent noise variances uniformly on $[.04,.16]$. Thus Null retains identifying variation but has no changing off-diagonal entries. In all six designs, the latent variables are conditionally Gaussian and the measurement errors are independent Gaussian. The absolute quadratic form of the slope sum at a unit vector is bounded by $2(.45)(.75)=.675$, since each coordinate occurs twice. The smallest intercept eigenvalue is at least $.76$, ensuring positive definiteness.

\paragraph{Rotations and generating directions.}
All comparators receive $q$. The sequential fit uses the designated rank threshold and sets inactive slope rows and columns to zero. Varimax and promax rotate the estimated loadings $\widehat Q\widehat S^{1/2}$, where $\widehat S=\widehat Q^\top(\widehat C-\widehat\Psi)\widehat Q$ is truncated to be nonnegative definite, and transform the reduced precision coefficients accordingly. Oracle projects the generating columns into the estimated loading space. The latter three procedures do not estimate memberships and report on all pairs. Every procedure uses unit intercept diagonal and the same final entry cutoffs.

\paragraph{Graphical regression on factor scores.}
Zhang and Li (2023) model the precision matrix of observed variables as a linear function of covariates. They regress each variable on the others and on their products with the covariates, using a sparse group lasso penalty with one group per covariate. To apply their method to latent factors, we first computed weighted least squares scores $(L^\top\widehat\Psi^{-1}L)^{-1}L^\top\widehat\Psi^{-1}Y_i$, where $L$ is either the promax loading matrix (Promax+ZL) or the projection of the generating loadings onto the estimated loading space (Oracle+ZL). We then treated the scores as observed. The estimation error in the scores is not accounted for. Their model requires diagonal precision entries that do not vary with the covariates, which holds in Pairs.

We wrote our own implementation of their equation (9). As in their paper, we wrote the two penalty levels as $a\lambda_0$ and $(1-a)\lambda_0$ with $a\in\{0,.1,\ldots,1\}$, chose $(a,\lambda_0)$ for each regression by five-fold cross-validation, and combined the two estimates of each entry by keeping the one of smaller magnitude. We scaled the covariates to unit variance without centering them, so that the intercept refers to $x=0$. We considered two selection rules. The first uses the same cutoffs as the other methods, after scaling to unit intercept diagonal. The second, labeled CV, reports every nonzero estimate, as in their paper. The CV rule selected many false edges even with the generating loadings. With the common cutoffs, Oracle+ZL had a higher MCC for changing edges than the joint fit at $n=800$ and a similar one at the larger sample sizes. With promax loadings neither rule performed well.

\paragraph{Fixed memberships.}
This comparator holds the inferred active sets fixed. We ran the sequential algorithm in the given order, its reverse, and four seeded random orders. We used rank cutoffs $c n^{-1/4}$ with $c\in(.80/3)\{2.6,3.0,3.4,3.8\}$, both with and without first zeroing eigenvalues of the whitened contrasts whose magnitudes were below the cutoff or equal to it. Among the runs returning all directions we took the most frequent collection of memberships, breaking ties by first occurrence. We recomputed its directions from the original stacks. Without a complete run, or with a recomputed basis of condition number above 100, we reverted to the original sequential pass.
For a complete set of directions we optimized the observed negative log likelihood plus $.25\sum_{j<k}\log(1+nH_{0,jk}^2)$, restricting the slopes to the inferred blocks. The intercept diagonal was fixed at one. We retained the starting estimate on optimization failure and kept partial fits unchanged.

\paragraph{Numerical results for Pairs.}
Table~\ref{tab:pairs} gives the values plotted in Section 5.2 and those for the comparators omitted there.

\begin{table}[htbp]\centering\small
\caption{Numerical values for the comparison in the Pairs design shown in the main paper. Joint is the two-step estimator, and Sequential is its first step alone. Fixed constrains the active sets during likelihood refinement. Sequential, Promax, and Varimax use the same reduced moments. Oracle uses the generating loading directions. ZL denotes graphical regression on factor scores, with the common cutoffs or with all nonzero estimates (CV).}\label{tab:pairs}
\begin{tabular}{@{}rl rrr rrr@{}}\toprule
&&\multicolumn{3}{c}{Changes}&\multicolumn{3}{c}{Intercept}\\
\cmidrule(lr){3-5}\cmidrule(lr){6-8}
$n$&Method&TPR&FDR&MCC&TPR&FDR&MCC\\\midrule
800 & Joint & .882 & .003 & .923 & .236 & .535 & .251 \\
 & Fixed & .123 & .060 & .139 & .046 & .225 & .000 \\
 & Sequential & .072 & .056 & .090 & .044 & .181 & .001 \\
 & Promax & .323 & .836 & .179 & .170 & .849 & .045 \\
 & Varimax & .337 & .842 & .177 & .000 & .000 & .000 \\
 & Oracle & 1.000 & .155 & .914 & .662 & .000 & .788 \\
 & Promax+ZL & .040 & .483 & .076 & .138 & .830 & .045 \\
 & Oracle+ZL & .966 & .000 & .982 & .116 & .000 & .228 \\
 & Promax+ZL (CV) & .868 & .947 & .064 & .894 & .887 & .012 \\
 & Oracle+ZL (CV) & 1.000 & .635 & .574 & 1.000 & .403 & .732 \\
\addlinespace[3pt]
1600 & Joint & .996 & .001 & .997 & .488 & .250 & .549 \\
 & Fixed & .927 & .045 & .908 & .428 & .597 & .300 \\
 & Sequential & .361 & .065 & .371 & .222 & .380 & .062 \\
 & Promax & .404 & .821 & .217 & .212 & .880 & .012 \\
 & Varimax & .444 & .815 & .235 & .000 & .000 & .000 \\
 & Oracle & 1.000 & .023 & .987 & .926 & .000 & .957 \\
 & Promax+ZL & .134 & .695 & .164 & .184 & .883 & .008 \\
 & Oracle+ZL & 1.000 & .000 & 1.000 & .510 & .000 & .672 \\
 & Promax+ZL (CV) & .946 & .950 & .061 & .928 & .890 & -.007 \\
 & Oracle+ZL (CV) & 1.000 & .613 & .595 & 1.000 & .363 & .761 \\
\addlinespace[3pt]
2400 & Joint & .998 & .001 & .998 & .614 & .194 & .665 \\
 & Fixed & 1.000 & .025 & .986 & .580 & .483 & .479 \\
 & Sequential & .702 & .066 & .713 & .468 & .624 & .187 \\
 & Promax & .462 & .829 & .226 & .230 & .891 & -.004 \\
 & Varimax & .508 & .828 & .239 & .000 & .000 & .000 \\
 & Oracle & 1.000 & .005 & .997 & .998 & .000 & .999 \\
 & Promax+ZL & .234 & .730 & .216 & .212 & .888 & .001 \\
 & Oracle+ZL & 1.000 & .000 & 1.000 & .850 & .000 & .910 \\
 & Promax+ZL (CV) & .962 & .951 & .055 & .962 & .887 & .018 \\
 & Oracle+ZL (CV) & 1.000 & .601 & .605 & 1.000 & .360 & .764 \\
\bottomrule\end{tabular}
\end{table}

\section{Effects of Penalties and Decision Rules on Graph Selection}\label{sec:pen}
The penalties affect the fitted coefficients, whereas the rule for declaring rows active is applied after fitting. To assess each penalty, we refitted the model after removing either the row penalty or the slope entry penalty, keeping the determinant and intercept terms (Table~\ref{tab:pen}). To assess the decision rule, we kept the original estimates and declared a row active if its largest absolute entry exceeded the entry cutoff. This \emph{maximum rule} changes only the norm, since both rules use the same cutoff. The paired standard errors describe variation across simulated data sets. In Pairs at $n=800$, the larger contribution came from shrinking individual entries.

\begin{table}[htbp]\centering\small
\caption{Changing edges in Pairs at $n=800$. The difference is the joint MCC minus that of the indicated alternative.}\label{tab:pen}
\begin{tabular}{@{}lrrrrr@{}}\toprule
Procedure&TPR&FDR&MCC&Difference&Paired s.e.\\\midrule
Joint & .882 & .003 & .923 & -- & -- \\
No row penalty & .829 & .003 & .896 & .027 & .011 \\
No slope-entry penalty & .219 & .174 & .381 & .542 & .021 \\
Maximum rule & .859 & .003 & .899 & .023 & .012 \\
\bottomrule\end{tabular}
\end{table}

\paragraph{Effect of the row penalty.}
The row penalty is used to estimate memberships, and its cost for each active row grows with $\log n$. Its effect should therefore appear mainly at the larger sample sizes. Table~\ref{tab:rowpen} compares fits with and without this penalty in all six designs. At $n=1600$ and $n=2400$, the penalty raised the number of data sets in which all memberships were recovered in every design, and it raised the MCC for changing edges in every design that has them. The gains were largest in Four and Triangle, in which each covariate changes more than two edges. At $n=800$, the penalty did not improve the MCC consistently. In Triangle it lowered the MCC by $.102$, because it also shrank rows with real but weakly estimated effects.

\begin{table}[htbp]\centering\small
\caption{Fits with and without the row penalty. The columns under Memberships count the data sets, out of 100, in which all memberships were recovered. The difference is the MCC for changing edges with the penalty minus that without it. Null has no changing edges.}\label{tab:rowpen}
\begin{tabular}{@{}lr rr rrrr@{}}\toprule
&&\multicolumn{2}{c}{Memberships}&\multicolumn{4}{c}{MCC for changes}\\
\cmidrule(lr){3-4}\cmidrule(lr){5-8}
Design&$n$&With&Without&With&Without&Difference&Paired s.e.\\\midrule
Pairs & 800 & 76 & 49 & .923 & .896 & .027 & .011 \\
 & 1600 & 98 & 84 & .997 & .980 & .018 & .005 \\
 & 2400 & 99 & 92 & .998 & .990 & .009 & .003 \\
\addlinespace[3pt]
Four & 800 & 26 & 5 & .456 & .451 & .005 & .020 \\
 & 1600 & 84 & 36 & .846 & .749 & .098 & .013 \\
 & 2400 & 92 & 67 & .952 & .901 & .050 & .009 \\
\addlinespace[3pt]
Triangle & 800 & 6 & 3 & .305 & .408 & -.102 & .018 \\
 & 1600 & 74 & 41 & .876 & .805 & .071 & .011 \\
 & 2400 & 86 & 68 & .965 & .929 & .036 & .008 \\
\addlinespace[3pt]
Eight & 800 & 76 & 67 & .892 & .912 & -.021 & .020 \\
 & 1600 & 97 & 91 & .995 & .986 & .009 & .004 \\
 & 2400 & 98 & 96 & .997 & .994 & .003 & .002 \\
\addlinespace[3pt]
Pure & 800 & 73 & 50 & .904 & .905 & -.001 & .018 \\
 & 1600 & 96 & 85 & .995 & .979 & .016 & .005 \\
 & 2400 & 97 & 92 & .996 & .990 & .007 & .003 \\
\addlinespace[3pt]
Null & 800 & 12 & 20 & -- & -- & -- & -- \\
 & 1600 & 87 & 70 & -- & -- & -- & -- \\
 & 2400 & 95 & 87 & -- & -- & -- & -- \\
\bottomrule\end{tabular}
\end{table}

\begin{table}[htbp]\centering\small
\caption{Additional designs. The last column reports change MCC for the maximum rule, except in Null where it reports FDR. Null has no changing edges, and hence no change TPR or MCC.}\label{tab:extra}
\begin{tabular}{@{}lr rrr rrr r@{}}\toprule
&&\multicolumn{3}{c}{Changes}&\multicolumn{3}{c}{Intercept}&\\
\cmidrule(lr){3-5}\cmidrule(lr){6-8}
Design&$n$&TPR&FDR&MCC&TPR&FDR&MCC&Maximum\\\midrule
Four & 800 & .287 & .006 & .456 & .128 & .616 & .104 & .420 \\
 & 1600 & .741 & .001 & .846 & .442 & .464 & .412 & .848 \\
 & 2400 & .915 & .000 & .952 & .628 & .326 & .597 & .952 \\
\addlinespace[3pt]
Triangle & 800 & .165 & .016 & .305 & .086 & .462 & .058 & .248 \\
 & 1600 & .792 & .000 & .876 & .260 & .643 & .106 & .881 \\
 & 2400 & .939 & .001 & .965 & .353 & .585 & .193 & .967 \\
\addlinespace[3pt]
Eight & 800 & .854 & .001 & .892 & .253 & .396 & .283 & .869 \\
 & 1600 & .991 & .000 & .995 & .482 & .206 & .543 & .992 \\
 & 2400 & .994 & .000 & .997 & .645 & .157 & .683 & .997 \\
\addlinespace[3pt]
Pure & 800 & .862 & .004 & .904 & .258 & .505 & .261 & .889 \\
 & 1600 & .992 & .001 & .995 & .474 & .325 & .514 & .995 \\
 & 2400 & .994 & .001 & .996 & .628 & .207 & .665 & .997 \\
\addlinespace[3pt]
Null & 800 & -- & .060 & -- & .074 & .458 & .059 & .060 \\
 & 1600 & -- & .050 & -- & .223 & .416 & .233 & .050 \\
 & 2400 & -- & .030 & -- & .277 & .319 & .320 & .030 \\
\bottomrule\end{tabular}
\end{table}

In Four, where a covariate changes four edges instead of two, the row norm increased the MCC for changing edges at $n=800$ from $.420$ under the maximum rule to $.456$. At $n=2400$, the MCC was $.952$ for both rules. In Triangle at $n=800$, the Euclidean norm rule recovered more changing edges but still missed most of them. At the two larger sample sizes, the change MCC of the two rules differed by at most $.005$ in every nonnull design of Table~\ref{tab:extra}. Under Null, the joint fit reported at least one false change in six, five, and three of the 100 data sets, respectively. Because these estimates are based on few events, small differences between procedures are difficult to interpret.

\begin{table}[htbp]\centering\small
\caption{Comparison methods in the Pure design. The joint estimates appear in Table~\ref{tab:extra}.}\label{tab:pure}
\begin{tabular}{@{}lr rrr rrr@{}}\toprule
&&\multicolumn{3}{c}{Changes}&\multicolumn{3}{c}{Intercept}\\
\cmidrule(lr){3-5}\cmidrule(lr){6-8}
Method&$n$&TPR&FDR&MCC&TPR&FDR&MCC\\\midrule
Sequential & 800 & .052 & .043 & .069 & .036 & .144 & .002 \\
 & 1600 & .286 & .044 & .307 & .166 & .323 & .047 \\
 & 2400 & .649 & .065 & .637 & .410 & .548 & .152 \\
\addlinespace[3pt]
Promax & 800 & 1.000 & .146 & .919 & .666 & .000 & .791 \\
 & 1600 & 1.000 & .019 & .990 & .952 & .000 & .972 \\
 & 2400 & 1.000 & .010 & .995 & .996 & .000 & .998 \\
\addlinespace[3pt]
Varimax & 800 & 1.000 & .172 & .904 & .000 & .000 & .000 \\
 & 1600 & 1.000 & .047 & .975 & .000 & .000 & .000 \\
 & 2400 & 1.000 & .035 & .981 & .000 & .000 & .000 \\
\addlinespace[3pt]
Oracle & 800 & 1.000 & .144 & .920 & .662 & .000 & .788 \\
 & 1600 & 1.000 & .019 & .990 & .942 & .000 & .966 \\
 & 2400 & 1.000 & .010 & .995 & .996 & .000 & .998 \\
\bottomrule\end{tabular}
\end{table}

When each measurement loads on just one factor, a rotation that simplifies the loading matrix can recover the generating directions accurately. In particular, promax achieved scores close to those of the oracle in Table~\ref{tab:pure}. In Pairs, where each measurement typically loads on every factor, this agreement disappeared. The joint fit uses information from the precision changes in either design.
\section{Gene Expression in Breast and Gynecological Tumors}\label{sec:tcga}
The analysis of 1670 primary tumors illustrates what can be reported when no pair qualifies for the graph. We used one tumor per participant in the archive from The Cancer Genome Atlas (TCGA) matched to protein and survival records. The cohorts comprised 839 breast, 425 endometrial, 237 ovarian, and 169 cervical tumors. With breast tumors as the reference, three indicators compared endometrial ($E$), ovarian ($O$), and cervical ($C$) tumors. We centered $\log_2(1+\cdot)$-transformed expression within cohort and divided each gene by its pooled within-cohort root mean square. We fitted three factors with unrestricted loadings and gene-specific noise variances.

The cell cycle panel comprised CDK1, CCNB1, CCNE1, CCNE2, PCNA, and FOXM1. The epithelial--mesenchymal transition panel comprised FN1, CDH2, COL6A1, CLDN7, CDH1, CTNNB1, and SERPINE1. The hormone panel comprised INPP4B, GATA3, and BCL2. We used the panels to choose the measurements and the factor dimension.

\paragraph{Mixing of the fitted loading columns.}
The first two factors shared the membership $\{O,C\}$. The third had membership $\{E,O,C\}$. Hence
\[
 \widehat D_1=\widehat D_2=\{1,2\},\qquad
 \widehat D_3=\{1,2,3\}.
\]
The first two loading columns can mix freely, and either can be added to the third. Every pair therefore includes a factor whose membership occurs twice. For each pair $j,k$, Corollary 1 classifies a slope as ambiguous if any entry in $\widehat D_j\times\widehat D_k$ exceeds the cutoff in absolute value and as zero otherwise.

Let $A=\{1,2\}$. For pair 1--2 the relevant rectangle is $A\times A$, and for pairs 1--3 and 2--3 it is $A\times\{1,2,3\}$. Thus the two maxima
\[
 b_h=\max_{i,l\in A}|\widehat H_{h,il}|,\qquad
 c_h=\max_{i\in A}|\widehat H_{h,i3}|
\]
suffice to apply Corollary 1. In particular, the diagonal entry at $(3,3)$ belongs to none of these rectangles. Table~\ref{tab:rectangles} gives the fitted maxima.

\begin{table}[htbp]\centering\small
\caption{Breast and gynecological tumors. The maxima describe one fitted representation. All three pairs received the same classification within each row.}\label{tab:rectangles}
\begin{tabular}{@{}lrrrrl@{}}\toprule
Coefficient&Cutoff&$b_h$&$c_h$&$|\widehat H_{h,33}|$&All pairs\\\midrule
Intercept (breast) & 0.156 & 1.000 & 0.008 & 1.000 & Ambiguous \\
Endometrial & 0.190 & 0.009 & 0.001 & 4.849 & Zero \\
Ovarian & 0.235 & 0.355 & 0.011 & 5.780 & Ambiguous \\
Cervical & 0.269 & 2.022 & 1.272 & 7.700 & Ambiguous \\
\bottomrule\end{tabular}
\end{table}

The same pattern can also be understood directly from the marked coefficient matrices. For example, in $\widehat H_O$ the off-diagonal entry between factors 1 and 2 was $.355$ in the fitted representation, above the cutoff of $.235$. Mixing columns 1 and 2 alters this entry, so its size in one representation does not establish a change in the corresponding edge.

For $E$, the only mark occurs at $(3,3)$, which belongs to none of the three off-diagonal rectangles. By comparison, both the $O$ and $C$ slopes have a mark in the leading two-by-two block, which lies in every rectangle. The classification illustrates the difference between an estimated absence of change and a change whose status can depend on the representation. Ambiguity is entrywise and does not imply that all three entries can vanish simultaneously.

\section{Three Latent Factors in Eight Carcinoma Cohorts}\label{sec:pansup}
\paragraph{Participants and measurements.}
We used archived TCGA expression matrices, restricting to primary solid tumors with matching reverse phase protein arrays. The largest cohort, colorectal cancer, comprised 460 tumors. We used this cohort as the reference and seven uncentered indicators.

Within each cohort, we subtracted the mean of each $\log_2(1+\cdot)$-transformed expression measurement and then divided by the root mean square of its residuals across all participants. The cell cycle group contains CDK1, CCNB1, CCNE1, CCNE2, PCNA, and FOXM1. The lipid synthesis group contains FASN, ACACA, ACACB, SCD, and G6PD. The hormone signaling group contains ESR1, PGR, AR, GATA3, INPP4B, and BCL2. The three groups suggested $q=3$.

\begin{table}[htbp]\centering\small
\caption{Precision entries for the colorectal cohort and differences from this reference for each of the other seven cohorts. Asterisks denote selected entries. A row is active if its Euclidean norm exceeds the same cutoff.}\label{tab:pansites}
\begin{tabular}{@{}lrrrrrr@{}}\toprule
Cohort&$n$&Cutoff&Active rows&1--2&1--3&2--3\\\midrule
Colorectal & 460 & 0.140 & $\text{--}$ & $-0.222^{*}$ & $-0.155^{*}$ & $-0.190^{*}$ \\
Thyroid & 374 & 0.249 & $1,2$ & $0.000$ & $-0.042$ & $0.000$ \\
Lung adenocarcinoma & 356 & 0.252 & $1,2,3$ & $0.269^{*}$ & $-0.068$ & $-0.340^{*}$ \\
Prostate & 347 & 0.254 & $1,3$ & $0.039$ & $-0.401^{*}$ & $-0.108$ \\
Bladder & 337 & 0.256 & $1,3$ & $-0.021$ & $-0.042$ & $-0.015$ \\
Lung squamous cell & 309 & 0.263 & $3$ & $-0.045$ & $0.146$ & $0.016$ \\
Papillary kidney & 214 & 0.295 & $1,2,3$ & $-0.027$ & $-0.511^{*}$ & $0.004$ \\
Head and neck & 202 & 0.301 & $2,3$ & $-0.067$ & $0.002$ & $0.571^{*}$ \\
\bottomrule\end{tabular}
\end{table}

\paragraph{From active rows to edges.}
Table~\ref{tab:pansites} shows how the same set of active rows can lead to different graphs. The prostate and bladder contrasts both involved rows 1 and 3. In bladder tumors both rows were active through their diagonal entries and the off-diagonal coefficient was $-.042$. In prostate tumors the off-diagonal coefficient was $-.401$, whose magnitude exceeded the cutoff of $.254$. This single entry suffices to mark both rows.

\section{Molecular Covariates in Primary Breast Tumors}\label{sec:brcasupp}
The cohort analyses used mutually exclusive indicators of tumor type. Within a single tumor type, several molecular markers can vary together. Here we examine how the association between two latent expression patterns varied with four such markers in 1094 primary breast tumors from TCGA.

\paragraph{Covariates.}
We used the expression of four transcripts as continuous covariates. PTPRC, COL1A1, EPCAM, and PECAM1 have been used as markers of immune cells, fibroblasts, epithelial cells, and endothelial cells, respectively (Wu et al. 2020). For each transcript we transformed an expression value with midrank $r$ to $(r-1/2)/n-1/2$, so the reference profile corresponds to the four medians. The largest absolute pairwise rank correlation was $.473$.

\paragraph{Measurements and orientation.}
As measurements of the two factors, we used the four genes in the estrogen group of Paik et al. (2004), namely ESR1, PGR, BCL2, and SCUBE2, and the six T-cell markers of Danaher et al. (2017), namely CD6, CD3D, CD3E, SH2D1A, TRAT1, and CD3G. The model concerns the measurements centered at their conditional means given the covariates. We therefore regressed each of the ten $\log_2(1+\cdot)$-transformed measurements on an intercept and the four rank-transformed covariates and scaled the residuals to unit variance. The two-factor model allowed every gene to load on both factors. For each loading column, we computed the fraction of its squared norm in each panel and chose the one-to-one assignment maximizing the sum of the matched fractions. These fractions were $.596$ and $.812$. We chose signs to give a positive sum of loadings on each matched panel.

\begin{figure}[htbp]\centering
\includegraphics[width=\linewidth]{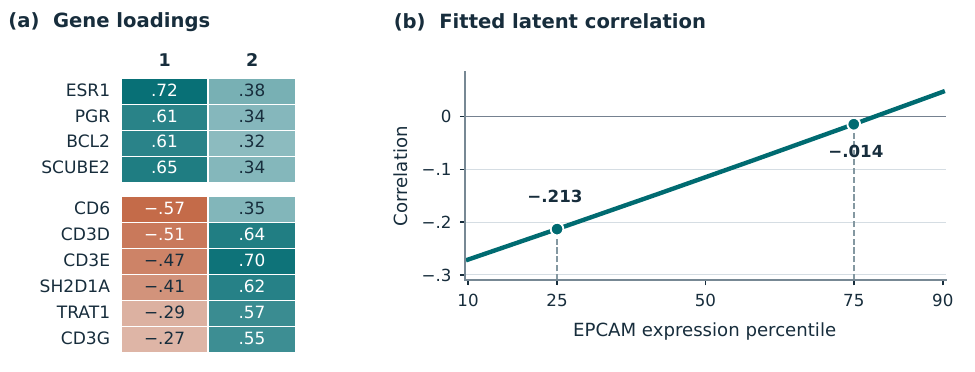}
\caption{Breast tumors. Panel (a) gives loadings for the estrogen group (top) and T-cell markers (bottom). Panel (b) varies EPCAM while holding the other three covariates at their medians. The curve uses the fitted precision matrix before thresholding. Dots mark the lower and upper quartiles of EPCAM.}\label{fig:brca}
\figalt{All four estrogen genes load more strongly on factor 1. Five of the six T-cell markers load more strongly on factor 2, with CD6 the exception. The fitted correlation increases from negative values toward zero as EPCAM rises between its quartiles.}
\end{figure}

\paragraph{Results.}
All four estrogen genes loaded more strongly in absolute value on factor 1, and five of six T-cell markers on factor 2 (Figure~\ref{fig:brca}). CD6 was the exception. Several T-cell markers also had sizeable negative loadings on factor 1.

The fit distinguished the two factors because the COL1A1 slope activated only row 1 and the PTPRC slope only row 2. Neither row was active for PECAM1. Its largest coefficient was the off-diagonal entry of $.291$, below the cutoff of $.360$. EPCAM was the only covariate with a selected off-diagonal coefficient ($-.403$, Table~\ref{tab:brcaslopes}). Holding the other three markers at their medians, the fitted latent correlation moved from $-.213$ at the lower quartile of EPCAM to $-.014$ at its upper quartile. Since all fourteen transcripts came from bulk tissue, differences in cell composition could contribute to this pattern.

The smallest fitted precision eigenvalue over observed profiles was $.179$. The segment in Figure~\ref{fig:brca}(b), from the tenth to the ninetieth EPCAM percentile, lies in the convex hull of observed profiles. Since the precision is affine in the covariates, it is positive definite along this segment.

\begin{table}[htbp]\centering\small
\caption{Breast tumor fit. The reference is the profile of four medians. Asterisks mark entries exceeding the absolute cutoff in column two. A row is active if its Euclidean norm exceeds the same cutoff. The intercept diagonal is fixed.}\label{tab:brcaslopes}
\begin{tabular}{@{}lrrrrr@{}}\toprule
Marker&Cutoff&Active rows&Diagonal 1&Diagonal 2&Edge 1--2\\\midrule
Intercept & 0.174 & -- & $1.000$ & $1.000$ & $0.115$ \\
PTPRC & 0.343 & 2 & $0.107$ & $1.093^{*}$ & $-0.133$ \\
COL1A1 & 0.334 & 1 & $1.104^{*}$ & $0.009$ & $-0.037$ \\
EPCAM & 0.324 & 1,2 & $-0.069$ & $-0.025$ & $-0.403^{*}$ \\
PECAM1 & 0.360 & -- & $0.075$ & $0.008$ & $0.291$ \\
\bottomrule\end{tabular}
\end{table}

\paragraph{The EPCAM contrast.}
With other markers at their medians, the fitted precision at fractional EPCAM rank $p$ is $\widehat H_0+(p-1/2)\widehat H_{\mathrm{EPCAM}}$. The change in the off-diagonal entry between the first and third quartiles is therefore half the fitted slope, or $-.201$.

\section{Sensitivity of the Tumor Analyses to the Penalty Weights}\label{sec:weights}
All analyses used the weights $\alpha=.5$, $\beta=7$, $\gamma=1$, and $\delta=14$. To see how much the tumor results depend on this choice, we decreased or increased one weight at a time by 10\% or 20\% and kept the other three at these values. This gives 16 refits of each analysis. The data, initial estimates, and decision cutoffs were unchanged. We matched the factors of each refit to those of the original fit by the absolute cosines between loading columns, all of which were at least $.99$. Table~\ref{tab:weights} reports the carcinoma analysis and the breast tumor analysis with continuous markers.

\begin{table}[htbp]\centering\small
\caption{Refits with one penalty weight changed. The membership columns list covariates added to ($+$) or removed from ($-$) the memberships of the factors in parentheses, relative to the original fit. The other columns give coefficients, with asterisks for selected entries.}\label{tab:weights}
\begin{tabular}{@{}lcrrcr@{}}\toprule
&\multicolumn{3}{c}{Eight carcinoma cohorts}&\multicolumn{2}{c}{Breast tumors}\\
\cmidrule(lr){2-4}\cmidrule(l){5-6}
&Membership&Colorectal&Lung adeno.&Membership&EPCAM\\
Weight&differences&edge 1--3&change 1--2&differences&change 1--2\\\midrule
Default & none & $-0.155^{*}$ & $0.269^{*}$ & none & $-0.403^{*}$ \\
\addlinespace
$\alpha=.4$ & none & $-0.143^{*}$ & $0.270^{*}$ & none & $-0.428^{*}$ \\
$\alpha=.45$ & none & $-0.152^{*}$ & $0.269^{*}$ & none & $-0.414^{*}$ \\
$\alpha=.55$ & $-$papillary kidney (2) & $-0.161^{*}$ & $0.266^{*}$ & none & $-0.396^{*}$ \\
$\alpha=.6$ & $-$papillary kidney (2) & $-0.175^{*}$ & $0.265^{*}$ & none & $-0.391^{*}$ \\
\addlinespace
$\beta=5.6$ & none & $-0.009$ & $0.266^{*}$ & none & $-0.431^{*}$ \\
$\beta=6.3$ & none & $-0.011$ & $0.272^{*}$ & none & $-0.426^{*}$ \\
$\beta=7.7$ & $-$papillary kidney (2) & $-0.169^{*}$ & $0.264^{*}$ & none & $-0.393^{*}$ \\
$\beta=8.4$ & $-$papillary kidney (2) & $-0.186^{*}$ & $0.257^{*}$ & none & $-0.385^{*}$ \\
\addlinespace
$\gamma=.8$ & none & $-0.160^{*}$ & $0.267^{*}$ & none & $-0.400^{*}$ \\
$\gamma=.9$ & none & $-0.155^{*}$ & $0.266^{*}$ & none & $-0.401^{*}$ \\
$\gamma=1.1$ & none & $-0.147^{*}$ & $0.268^{*}$ & none & $-0.406^{*}$ \\
$\gamma=1.2$ & none & $-0.010$ & $0.271^{*}$ & none & $-0.421^{*}$ \\
\addlinespace
$\delta=11.2$ & none & $-0.170^{*}$ & $0.281^{*}$ & none & $-0.398^{*}$ \\
$\delta=12.6$ & none & $-0.161^{*}$ & $0.273^{*}$ & none & $-0.401^{*}$ \\
$\delta=15.4$ & none & $-0.147^{*}$ & $0.262^{*}$ & none & $-0.406^{*}$ \\
$\delta=16.8$ & $-$papillary kidney (2) & $-0.142^{*}$ & $0.255^{*}$ & none & $-0.410^{*}$ \\
\bottomrule\end{tabular}
\end{table}

\paragraph{Eight carcinoma cohorts.}
Every refit selected the same five changes as the original fit and no others. Their magnitudes varied by less than 20\%. The change on edge 1--2 in lung adenocarcinoma stayed closest to its cutoff of $.252$, with estimates between $.255$ and $.281$. The memberships differed in five refits ($\alpha=.55$, $\alpha=.6$, $\beta=7.7$, $\beta=8.4$, and $\delta=16.8$), where papillary kidney tumors no longer affected factor 2. The corresponding row norm in the original fit was only $5\%$ above its cutoff. The memberships remained pairwise incomparable, so all three pairs stayed eligible. The colorectal edge 1--3 was less stable. It was selected in the original fit with a coefficient of $-.155$ against a cutoff of $.140$, but its estimate was close to zero at $\beta=5.6$, $\beta=6.3$, and $\gamma=1.2$. The other two colorectal edges were selected in every refit.

The abrupt loss of this edge reflects two nearby local minima of the objective, one with the edge and one without it. As a check, we also started the optimizer at each setting from the estimates obtained at the other settings. At $\gamma=1.2$, this lowered $F_n$ by only $.04$ and restored the edge. At the two smaller values of $\beta$, it lowered $F_n$ by at most $.02$ and the edge remained absent. The data therefore give little basis for deciding whether this edge is present.

\paragraph{Breast tumors with continuous markers.}
The memberships were the same in all 16 refits, and EPCAM was always the only covariate with a selected change. Its coefficient lay between $-.431$ and $-.385$, with a cutoff of $.324$ in absolute value. Starting from the estimates at other settings did not change any decision.

\paragraph{Breast and gynecological tumors.}
The analysis in Section S6 gave the same memberships and the same classification of every entry in all 16 refits.

\section*{References}
\begingroup\parindent0pt\everypar{\hangindent1.5em\hangafter1 }
Chakrabarty, D. and Huang, Z. (2015), `Recognizing coverage functions', \emph{SIAM Journal on Discrete Mathematics} \textbf{29}(3), 1585--1599.\par
Danaher, P., Warren, S., Dennis, L., D'Amico, L. et~al. (2017), `Gene expression markers of tumor infiltrating leukocytes', \emph{Journal for ImmunoTherapy of Cancer} \textbf{5}, 18.\par
Paik, S., Shak, S., Tang, G., Kim, C. et~al. (2004), `A multigene assay to predict recurrence of tamoxifen-treated, node-negative breast cancer', \emph{New England Journal of Medicine} \textbf{351}, 2817--2826.\par
Sperner, E. (1928), `Ein {Satz} {\"u}ber {Untermengen} einer endlichen {Menge}', \emph{Mathematische Zeitschrift} \textbf{27}, 544--548.\par
Wu, S.~Z., Roden, D.~L., Wang, C., Holliday, H. et~al. (2020), `Stromal cell diversity associated with immune evasion in human triple-negative breast cancer', \emph{The EMBO Journal} \textbf{39}(19), e104063.\par
Zhang, J. and Li, Y. (2023), `High-dimensional {Gaussian} graphical regression models with covariates', \emph{Journal of the American Statistical Association} \textbf{118}, 2088--2100.\par
\endgroup

\end{document}